\ifdefined\XeTeXversion
  \RequirePackage[T1]{fontenc}
\fi
\documentclass[journal,onecolumn]{IEEEtran}

\usepackage{amsmath,amssymb,amsthm}
\usepackage{microtype}
\usepackage{tikz}
\usepackage{cite}
\usepackage{hyperref}
\usepackage{cleveref}

\def\ManuscriptPDFTitle{Upper Bounds on the Number of Nonzero Weights of
Repeated-Root Cyclic Codes}
\def\ManuscriptPDFKeywords{Repeated-root cyclic code, Hamming weight, orbit bound, group action, multiplier, lifting obstruction}
\hypersetup{
  hidelinks,
  pdftitle={\ManuscriptPDFTitle},
  pdfauthor={Tingting Wu, Lanqiang Li, Xianhong Xie},
  pdfsubject={Orbit bounds for repeated-root cyclic codes},
  pdfkeywords={\ManuscriptPDFKeywords}
}

\newtheorem{theorem}{Theorem}[section]
\newtheorem{proposition}[theorem]{Proposition}
\newtheorem{lemma}[theorem]{Lemma}
\newtheorem{corollary}[theorem]{Corollary}
\theoremstyle{definition}
\newtheorem{example}[theorem]{Example}
\theoremstyle{remark}
\newtheorem{remark}[theorem]{Remark}

\crefname{theorem}{Theorem}{Theorems}
\Crefname{theorem}{Theorem}{Theorems}
\crefname{proposition}{Proposition}{Propositions}
\Crefname{proposition}{Proposition}{Propositions}
\crefname{lemma}{Lemma}{Lemmas}
\Crefname{lemma}{Lemma}{Lemmas}
\crefname{corollary}{Corollary}{Corollaries}
\Crefname{corollary}{Corollary}{Corollaries}
\crefname{example}{Example}{Examples}
\Crefname{example}{Example}{Examples}
\crefname{remark}{Remark}{Remarks}
\Crefname{remark}{Remark}{Remarks}

\title{\ManuscriptPDFTitle}
\author{Tingting Wu, Lanqiang Li, Xianhong Xie%
\thanks{Tingting Wu, Lanqiang Li and Xianhong Xie are with the School of Artificial Intelligence, Anhui Agricultural University, Hefei 230036, China (e-mail: wutingting58@163.com; lilanqiang716@126.com; xianhxie@ahau.edu.cn).}%
\thanks{Corresponding author: Xianhong Xie.}}

\begin{document}
\maketitle

\begin{abstract}
We derive two upper bounds on the number of distinct nonzero
Hamming weights of a repeated-root cyclic code of length \(N=p^s n\)
over \(\mathbb F_q\), where \(q=p^r\), \(s\geq1\) and \(p\nmid n\).
At this length, the Frobenius substitution \(c(x)\mapsto c(x^q)\)
fails to permute the coordinates.
By the Chinese remainder theorem, there is a unique unit \(b\)
modulo \(N\) satisfying \(b\equiv1\pmod{p^s}\) and \(b\equiv q\pmod n\).
The corresponding multiplier \(\mu_b:c(x)\mapsto c(x^b)\), which
we call the canonical lift, stabilizes every cyclic code of length \(N\) over \(\mathbb F_q\).
We obtain the first bound by adjoining \(\mu_b\) to the group
generated by cyclic shifts and nonzero scalar multiplications.
For the second bound, we adjoin all multipliers that stabilize the code.
Burnside's lemma reduces the
evaluation of both bounds to computing fixed-subcode dimensions.
For the canonical lift, a relative norm and a truncated \(p\)-adic
valuation give closed formulas for these dimensions and the ranks of
the lifting obstructions, even when \(p\) divides the order of the
induced field automorphism. For the full multiplier stabilizer,
we compute the contribution of each cycle of primary components
from the rank of a matrix over a fixed field. Each matrix has
at most \(p^s\) columns.
For a family of binary repeated-root cyclic codes of
length $2n$, the lifted multiplier strictly improves the shift-and-scalar
bound for every odd $n\ge 5$. The full multiplier stabilizer gives a
further strict improvement if and only if $2$ does not generate the
group of units modulo $n$.
\end{abstract}


\section{Introduction}

Let \(\mathcal C\) be a cyclic code of length \(N\) and dimension
\(K\) over the finite field \(\mathbb F_q\).
Define the nonzero Hamming weight spectrum of \(\mathcal C\)
and its cardinality by
\[
\operatorname{WS}(\mathcal C)
=\{\operatorname{wt}_H(c):c\in\mathcal C\setminus\{0\}\},
\qquad
s(\mathcal C)=|\operatorname{WS}(\mathcal C)|.
\]

Delsarte~\cite{delsarte-1973-four-parameters} identified
\(s(\mathcal C)\) as one of four fundamental parameters of a linear code
and showed that it bounds the covering radius of \(\mathcal C^\perp\)
from above. The Assmus--Mattson theorem~\cite{assmus-mattson-1969-designs}
gives sufficient conditions under which the supports of codewords
of a given weight form a \(t\)-design.
These two connections make upper bounds on \(s(\mathcal C)\) the object of interest.

Since every cyclic code is linear, the \(q^K-1\) nonzero codewords
of \(\mathcal C\) can be partitioned into sets of \(q-1\) nonzero
scalar multiples of a single codeword, all of the same Hamming weight. Hence,
\begin{equation}\label{eq:scalar-bound}
	s(\mathcal{C})\le \frac{q^{K}-1}{q-1}.
\end{equation}
For general \(K\)-dimensional linear codes over \(\mathbb F_q\)
with no restriction on the code length, Shi et al.~\cite{shi-2019-how-many-weights}
proved that~\eqref{eq:scalar-bound} is attained when
$q=2$ or $K=2$ and conjectured attainability in general.
Alderson and Neri~\cite{alderson-2019-maximum-weight-spectrum}
subsequently proved the conjecture.
Shi et al.~\cite{shi-2020-cyclic-weights} derived upper and lower bounds
on the maximum number of distinct nonzero weights among cyclic codes
of length \(N\) and dimension \(K\) over \(\mathbb F_q\).
They also obtained a sharper upper bound for strongly cyclic codes, in which every nonzero
codeword has period $N$.

For a fixed cyclic code \(\mathcal C\), the right-hand side
of~\eqref{eq:scalar-bound} counts the orbits of nonzero scalar
multiplication on \(\mathcal C\setminus\{0\}\). Adjoining the cyclic
shift preserves Hamming weight and reduces the orbit count whenever
it merges two scalar orbits. For simple-root cyclic codes,
Chen and Zhang~\cite{a_tight_upper_bound_on_the_number_of_non-zero_weights_of_a_cyclic_code}
computed this orbit count and characterized equality.
Chen et al.~\cite{improved_upper_bounds_on_the_number_of_non-zero_weights_of_cyclic_codes}
obtained sharper bounds in many cases by adjoining the multiplier
\(c(x)\mapsto c(x^q)\).
Related bounds have been studied for quasi-cyclic
codes~\cite{shi-2020-quasi-cyclic-weights,li-2023-quasi-cyclic-weight-bound},
simple-root constacyclic
codes~\cite{zhang-2023-constacyclic-weight-bound,chen-fu-liu-2024-constacyclic},
and simple-root quasi-twisted codes~\cite{liu-yu-li-2027-quasi-twisted}.
For one-generator quasi-cyclic and quasi-twisted codes,
the authors of~\cite{li-2023-quasi-cyclic-weight-bound,liu-yu-li-2027-quasi-twisted}
also considered adjoining a multiplier. In the quasi-cyclic
representation, the substitution \(x\mapsto x^q\) permutes the positions
within each block when the block length is coprime to \(q\).

Applied to an entire cyclic codeword, this substitution permutes the
\(N\) coordinates if and only if \(\gcd(q,N)=1\).
This requirement fails at a repeated-root length \(N=Pn\), where \(P=p^s\),
\(q=p^r\), \(s\geq1\) and \(p\nmid n\).
By the Chinese remainder theorem (CRT), \(q\bmod n\) has a unique
lift \(b\) modulo \(N\) satisfying \(b\equiv1\pmod P\).
The corresponding multiplier is
\begin{equation}\label{eq:canonical-multiplier}
\mu_b:c(x)\longmapsto c(x^b)\pmod{x^N-1}.
\end{equation}
{We call \(\mu_b\) the canonical lift of the Frobenius substitution. It stabilizes every cyclic code
of length \(N\) over \(\mathbb F_q\). For a fixed code
\(\mathcal C\), its full multiplier stabilizer \(A_{\mathcal C}\)
consists of the units modulo \(N\) whose induced permutations of the
irreducible factors of \(x^n-1\) preserve their multiplicities in the
generator polynomial of \(\mathcal C\).

Let \(G_0\) be the group induced on \(\mathcal C\) by the cyclic shift
and nonzero scalar multiplications. Adjoining \(\mu_b\) gives \(G_1\),
and adjoining all \(\mu_d\) with \(d\in A_{\mathcal C}\) gives
\(G_{\mathcal C}\). We then have $G_{0}\le G_{1}\le G_{\mathcal{C}}$, and each group preserves Hamming weight, so every orbit lies in a single weight class and enlarging the group can only merge orbits. Write \(B_G(\mathcal C)\) for the number of
\(G\)-orbits on \(\mathcal C\setminus\{0\}\). Then
\begin{equation}\label{eq:bounds}
s(\mathcal C)\leq B_{G_{\mathcal C}}(\mathcal C)
\leq B_{G_1}(\mathcal C)\leq B_{G_0}(\mathcal C).
\end{equation}}

Our main results concern the computation and sharpness of the bounds
in~\eqref{eq:bounds}.
\begin{enumerate}
\item For the canonical lift $\mu_b$, \cref{res:lifted-closed-fixed} and
\cref{res:lifted-obstruction-ranks} give closed formulas for fixed-subcode
dimensions and the ranks of the lifting-obstruction maps.
On each primary component, a relative norm determines whether
nonzero fixed residue classes exist. If they do, a truncated \(p\)-adic
valuation determines the highest level to which they lift.
The formulas hold even when $p$ divides the order of the induced
Frobenius automorphism.

\item For the full multiplier stabilizer, \cref{res:n012-T1}
reduces the fixed-point equations to one return map per cycle of
primary components. We analyze each return map in two ways.
\Cref{res:n012-T2} describes how its fixed space grows through the
successive layers. \Cref{thm:affine-return} computes the dimension
directly from a matrix over a fixed field. Each column
corresponds to a cycle of an affine permutation on \(\mathbb Z_P\)
that satisfies a norm condition. The rows impose the prescribed
root multiplicity.

\item An infinite family of
binary codes with nonzero lifting obstructions is given in
\cref{res:lifted-wild-family,res:lifted-wild-weights}.
Each code has exactly three nonzero weights, yet both multiplier bounds
tend to infinity as the length increases
(\cref{rem:lifted-wild-gap}). For a second binary family
of length $2n$, the $G_1$-bound strictly improves the $G_0$-bound
for every odd $n\geq5$. The full multiplier stabilizer further reduces
the orbit count if and only if $\operatorname{ord}_n(2)<\varphi(n)$
(\cref{res:n005-T4}). Each multiplier bound is exact if and only if
$n=5$, and the full multiplier bound exceeds the code length
precisely when $n\geq13$ (\cref{cor:odd-sharpness}).
\end{enumerate}

The remainder of the paper is organized as follows.
Section~\ref{sec:basic-bound} reviews repeated-root cyclic codes,
monomial operators, orbit counting, and the two forms of the CRT used below.
Section~\ref{sec:orbit-bounds} constructs
the three groups and compares their orbit bounds.
Section~\ref{sec:primary-fixed-spaces} develops the local
recursion and derives closed formulas for the canonical lift.
Section~\ref{sec:full-return} evaluates the return maps for the full
multiplier stabilizer. Section~\ref{sec:applications} compares the
bounds with exact weight spectra and characterizes strict improvement
and equality for a binary family.
Section~\ref{sec:conclusion} summarizes the main results.

\section{Preliminaries}
\label{sec:basic-bound}
We use the following notation throughout.
\begin{itemize}
\item Let \(p\) be a prime and let \(r,s,n\) be positive integers
with \(p\nmid n\). Set \(q=p^r\), \(P=p^s\), and \(N=Pn\).
\item For each positive integer \(m\), put
\(\mathbb Z_m:=\mathbb Z/m\mathbb Z\) and
\(\mathbb Z_m^*:=\{a\in\mathbb Z_m:\gcd(a,m)=1\}\).
\item\(\varphi(m)\) denotes Euler's totient function, and
\(\operatorname{ord}_m(a)\) denotes the multiplicative order of a unit
\(a\in\mathbb Z_m^*\).
\item For a positive integer \(A\), the symbol
\(v_p(A)\) denotes the largest integer \(v\geq0\) such that \(p^v\mid A\).
\item For
\(c=(c_0,\ldots,c_{N-1})\in\mathbb F_q^N\),
$\operatorname{supp}(c):=\{i:c_i\ne0\}$ and
$\operatorname{wt}_H(c):=|\operatorname{supp}(c)|.$
\item For every \(\mathbb F_q\)-vector space (or
\(\mathbb F_q\)-algebra) \(V\), let
\(I_V:V\to V\) denote the identity map.
For a nonnegative integer \(h\), \(I_h\) denotes the \(h\times h\)
identity matrix.
\end{itemize}

\subsection{Repeated-root cyclic codes}
For background on repeated-root cyclic codes, see Castagnoli
et al.~\cite{on_repeated-root_cyclic_codes} and
van Lint~\cite{van-lint-1991-repeated}.
Since \(p\nmid n\), we have \(\gcd(x^n-1,nx^{n-1})=1\).
Thus \(x^n-1\) is square-free. Write
\begin{equation}\label{eq:squarefree}
x^n-1=\prod_{j=1}^t f_j(x),
\end{equation}
where \(f_1(x),\ldots,f_t(x)\in\mathbb F_q[x]\) are pairwise distinct monic
irreducible polynomials. Then \[
x^N-1=(x^n-1)^P=\prod_{j=1}^t f_j(x)^P.
\]
\hspace*{0pt}Throughout this paper, we call a cyclic code over \(\mathbb F_q\)
a repeated-root cyclic code if its length \(N\) is divisible by \(p\).
This convention refers to the repeated roots of \(x^N-1\) and allows
the generator polynomial to be square-free.

A codeword
		\(c=(c_0,\ldots,c_{N-1})\in\mathbb F_q^N\) is identified with
	\(c(x)=\sum\limits_{i=0}^{N-1}c_ix^i\in R_N:=\mathbb F_q[x]/\langle x^N-1\rangle.\)  Under this identification, the
	cyclic shift corresponds to multiplication by \(x\) modulo \(x^N-1\).
	Consequently, a linear code \(\mathcal{C}\subseteq\mathbb F_q^N\) is cyclic if and only if it is an
ideal of \(R_N\). Each such code has a unique monic generator
polynomial
	\begin{equation}\label{eq:generator}
	g(x)=\prod_{j=1}^t f_j(x)^{e_j},
	\qquad 0\leq e_j\leq P,
	\end{equation}
such that \(\mathcal C=\langle g(x)\rangle\subseteq R_N\).
	The corresponding check polynomial is
$
	h(x):=\frac{x^N-1}{g(x)}
	=\prod_{j=1}^t f_j(x)^{m_j}$, where
	\begin{equation}\label{eq:mj}
		m_{j}:=P-e_{j},\qquad J:=\{j:m_{j}>0\},
	\end{equation}
	and then $K=\dim_{\mathbb{F}_{q}}\mathcal{C}=\deg h(x)=N-\deg g(x)$.

Set
\begin{equation}\label{eq:A-Phi}
	\mathcal{A}:=\mathbb{F}_{q}[x]/\langle h(x)\rangle,\qquad
	\Phi:\mathcal{A}\longrightarrow\mathcal{C},\quad
	[v(x)]\longmapsto g(x)v(x)\pmod{x^{N}-1}.
\end{equation}
Then $\Phi$ is an $\mathbb{F}_{q}$-linear isomorphism. For \(j\in J\), set
\(\mathcal A_j:=\mathbb F_q[x]/\langle f_j(x)^{m_j}\rangle\).

\subsection{Automorphism group and monomial operators}
\label{sec:monomial-operators}
Let \(V\) be a linear subspace of \(\mathbb F_q^N\). A map \(T:V\to V\)
is a Hamming isometry if it preserves the Hamming distance
\(d_H(c,c'):=\operatorname{wt}_H(c-c')\) for all \(c,c'\in V\).
Since \(T(c)-T(c')=T(c-c')\) for any \(\mathbb F_q\)-linear map \(T\),
a linear map is a Hamming isometry if and only if it preserves Hamming weight.

A \emph{monomial operator} on \(\mathbb F_q^N\) permutes the coordinates
and multiplies each resulting coordinate by a nonzero scalar that may
depend on the coordinate. It is linear and preserves the
number of nonzero coordinates. The \emph{monomial automorphism group}
of \(\mathcal C\) is
\[
\operatorname{MAut}(\mathcal C)
:=\{T:T\text{ is a monomial operator on }\mathbb F_q^N
\text{ and }T(\mathcal C)=\mathcal C\}.
\]
\hspace*{0pt}We use three operators on \(R_N\).
\begin{itemize}
\item \emph{Cyclic shift.} \(\rho\) sends
\((c_0,\ldots,c_{N-1})\) to \((c_{N-1},c_0,\ldots,c_{N-2})\),
equivalently,
\[
\rho(c(x))=xc(x)\pmod{x^N-1}.
\]

\item \emph{Scalar multiplication.} For \(\lambda\in\mathbb F_q^*\), the operator
\(\sigma_\lambda\) multiplies each coordinate by \(\lambda\), i.e.,
\[
\sigma_\lambda(c(x))=\lambda c(x).
\]

\item \emph{Exponent substitutions.} For any nonnegative integer \(a\), define
\[
\mu_a(c(x)):=c(x^a)\pmod{x^N-1}.
\]
\end{itemize}
Since \(x^N=1\) in \(R_N\), $\mu_a$ is a well-defined
\(\mathbb F_q\)-algebra endomorphism that depends only on \(a\bmod N\).
It sends \(x^i\) to \(x^{ai\bmod N}\) and hence permutes the coordinates
if and only if \(a\in\mathbb Z_N^*\). In that case, \(\mu_a\) is
an exponent multiplier, or simply a multiplier.
Its inverse is \(\mu_{a^{-1}}\).

Since \(\mathcal C\) is cyclic and linear, \(\rho\) and all
\(\sigma_\lambda\) belong to \(\operatorname{MAut}(\mathcal C)\).
However, a multiplier need not stabilize \(\mathcal C\).

Define the multiplier stabilizer of $\mathcal{C}$ by
\begin{equation}\label{eq:MC}
	A_{\mathcal{C}}
	:=\{a\in\mathbb{Z}_{N}^{*}:\mu_{a}(\mathcal{C})=\mathcal{C}\}.
\end{equation}
Its characterization in terms of \eqref{eq:generator} is given in
Section~III-B.

For $a\in\mathbb{Z}_{N}^{*}$, $A\in\mathbb{Z}_{N}$ and
$\lambda\in\mathbb{F}_{q}^{*}$, put
\begin{equation}\label{eq:T}
	\mathsf T_{a,A,\lambda}:=\rho^{A}\sigma_{\lambda}\mu_{a}=\lambda\rho^{A}\mu_{a}.
\end{equation}
The generators satisfy
\begin{equation}\label{eq:relations}
	\mu_{a}\rho=\rho^{a}\mu_{a},\qquad
	\mu_{a}\mu_{a'}=\mu_{aa'},\qquad
	\rho^{A}\rho^{A'}=\rho^{A+A'},
\end{equation}
and hence
\begin{equation}\label{eq:multiplication}
	\mathsf T_{a,A,\lambda}\,\mathsf T_{a',A',\lambda'}
	=\mathsf T_{aa',\,A+aA',\,\lambda\lambda'}.
\end{equation}
All three operators in \eqref{eq:T} are linear Hamming isometries.

\subsection{Group actions and orbit counting}
For an \(\mathbb F_q\)-linear map \(T:\mathcal C\to\mathcal C\),
define its fixed subcode by
\[
\operatorname{Fix}_{\mathcal{C}}(T)=\{c\in \mathcal{C}:T(c)=c\}.
\]

Burnside's lemma yields the following orbit-counting principle for
linear weight-preserving group actions
\cite{a_tight_upper_bound_on_the_number_of_non-zero_weights_of_a_cyclic_code,
improved_upper_bounds_on_the_number_of_non-zero_weights_of_cyclic_codes}.

\begin{proposition}\label{res:orbit-principle}
Let \(G\) be a finite group acting on \(\mathcal C\) by linear Hamming
isometries, and let \(B_G(\mathcal C)\) be the number of \(G\)-orbits
on \(\mathcal C\setminus\{0\}\). Then
\begin{equation}\label{eq:burnside}
	B_{G}(\mathcal{C})=\frac{1}{|G|}
	\sum_{T\in G}\Bigl(q^{\dim_{\mathbb{F}_{q}}\operatorname{Fix}_{\mathcal{C}}(T)}-1\Bigr),
\end{equation}
and $
s(\mathcal{C})\leq B_G(\mathcal{C})
$,
with equality if and only if every nonzero Hamming-weight class of \(\mathcal{C}\) is
a single \(G\)-orbit.
\end{proposition}
\begin{proof}
The number of \(G\)-orbits on
\(\mathcal C\setminus\{0\}\) is the average number of nonzero codewords
fixed by the elements of \(G\).  Since each
\(T\in G\) is linear, its fixed set in \(\mathcal{C}\) is a vector space, and deleting its
zero vector gives
\(q^{\dim_{\mathbb{F}_{q}}\operatorname{Fix}_{\mathcal{C}}(T)}-1\) fixed nonzero codewords, which gives \eqref{eq:burnside}.  Every orbit is contained in one weight
class, whence the inequality; equality holds precisely when all codewords
of each weight in $\operatorname{WS}(\mathcal{C})$ form one $G$-orbit.
\end{proof}

When a group $\widetilde{G}$ acts on $\mathbb{F}_{q}^{N}$ and stabilizes
$\mathcal{C}$, the induced group on $\mathcal{C}$ is its restriction,
\begin{equation}\label{eq:restriction}
	G:=\{T|_{\mathcal{C}}:T\in\widetilde{G}\}.
\end{equation}
The groups \(G_0\), \(G_1\) and \(G_{\mathcal C}\) in
Section~\ref{sec:orbit-bounds} are obtained by restricting the
corresponding ambient groups to \(\mathcal C\).

\subsection{Chinese remainder theorem}
\label{sec:crt}
We recall two consequences of the Chinese remainder theorem
(CRT)~\cite{dummit-foote-abstract-algebra}.

Since \(N=Pn\) and \(\gcd(P,n)=1\), reduction modulo \(P\) and \(n\)
gives the ring isomorphism
\begin{equation}\label{eq:crt-integers}
\mathbb Z_N\cong\mathbb Z_P\times\mathbb Z_n
\end{equation}
and by restriction to the units, the group isomorphism
\begin{equation}\label{eq:crt-units}
\mathbb Z_N^*\cong\mathbb Z_P^*\times\mathbb Z_n^*.
\end{equation}

Similarly, if \(h_1(x),\ldots,h_\ell(x)\) are pairwise coprime
nonconstant polynomials in \(\mathbb F_q[x]\), then
\begin{equation}\label{eq:crt-polynomials}
\mathbb F_q[x]\Big/\Big\langle\prod_{i=1}^{\ell}h_i(x)\Big\rangle
\cong \prod_{i=1}^{\ell}\mathbb F_q[x]/\langle h_i(x)\rangle.
\end{equation}

In particular, \eqref{eq:crt-polynomials} applied to
$\prod_{j\in J}f_{j}(x)^{m_{j}}$ yields
$\mathcal{A}\cong\prod_{j\in J}\mathcal{A}_{j}$.

\subsection{Canonical lift of the Frobenius exponent}
By~\eqref{eq:crt-units}, the exponent \(b\) in~\eqref{eq:canonical-multiplier}
is the unique unit in \(\mathbb Z_N^*\) satisfying
\begin{equation}\label{eq:b}
	b\equiv 1\pmod P,\qquad b\equiv q\pmod n .
\end{equation}
Since \(b\) is a unit modulo \(N\), \(\mu_b\) is a linear Hamming
isometry of \(\mathbb F_q^N\).
As shown in \cref{res:n002-T1}, $\mu_{b}$ stabilizes every cyclic code of length $N$ over
$\mathbb{F}_{q}$, i.e., $b\in A_{\mathcal{C}}$ for every $\mathcal{C}$.

On the square-free part \eqref{eq:squarefree}, $b\equiv q\pmod n$ makes
$\mu_{b}$ act as the Frobenius $q$-th power.

\subsection{Local chain-ring identifications}
Fix a monic irreducible $f(x)\mid x^{n}-1$ and an integer $m\ge 1$. Here \(r\) indexes the filtration. For
$0\le r\le m$, set
\begin{equation}\label{eq:Rfr}
	\mathcal{R}_{f,r}:=\mathbb{F}_{q}[x]/\langle f(x)^{r}\rangle,
	\qquad
	k:=\mathbb{F}_{q}[x]/\langle f(x)\rangle ,
\end{equation}
where \(\mathcal R_{f,0}=0\). Then
$\mathcal{R}_{f,m}$ is a finite chain ring with maximal ideal
$f(x)\mathcal{R}_{f,m}$ and residue field $k$. Its $f(x)$-adic filtration is
\[
\mathcal{R}_{f,m}\supseteq f(x)\mathcal{R}_{f,m}\supseteq\cdots
\supseteq f(x)^{m}\mathcal{R}_{f,m}=0 .
\]
For $0\le r<m$, identify the $r$-th successive quotient
$f(x)^{r}\mathcal{R}_{f,m}/f(x)^{r+1}\mathcal{R}_{f,m}$ with $k$ via
\begin{equation}\label{eq:quotient-id}
	f(x)^{r}z(x)\longmapsto\overline{z(x)} .
\end{equation}
Equivalently, the kernel of the natural projection
$\mathcal{R}_{f,r+1}\to\mathcal{R}_{f,r}$ is identified with $k$ by the
same rule.

For $j\in J$, write
\begin{equation}\label{eq:kj}
	k_{j}:=\mathbb{F}_{q}[x]/\langle f_{j}(x)\rangle
	\cong\mathbb{F}_{q^{\delta_{j}}},\qquad
	\delta_{j}:=\deg f_{j}(x),\qquad
	\alpha_{j}:=x+\langle f_{j}(x)\rangle .
\end{equation}
Let \(R\) be an \(\mathbb F_q\)-linear endomorphism of
\(\mathcal R_{f,m}\) preserving its \(f(x)\)-adic filtration.
For \(0\le r\le m\), let \(R_r\) denote the induced map on
\(\mathcal R_{f,r}\) and set
\begin{equation}\label{eq:Kr}
	K_{r}:=\ker\bigl(R_{r}-I_{\mathcal{R}_{f,r}}\bigr),\qquad K_{0}=0 .
\end{equation}
For \(0\le r<m\), let \(\overline R_r\) be the map induced on the
\(r\)-th successive quotient, identified with \(k\) via~\eqref{eq:quotient-id}.
For $y\in K_{r}$ and any lift $\widetilde{y}\in\mathcal{R}_{f,r+1}$ of $y$,
the defect $(R_{r+1}-I_{\mathcal{R}_{f,r+1}})\widetilde{y}$ lies in the
kernel of $\mathcal{R}_{f,r+1}\to\mathcal{R}_{f,r}$. Its class in
$\operatorname{coker}(\overline{R}_{r}-I_{k})$ is independent of the lift
and defines the $\mathbb{F}_{q}$-linear obstruction homomorphism
\begin{equation}\label{eq:theta}
	\theta_{r}:K_{r}\longrightarrow\operatorname{coker}\bigl(\overline{R}_{r}-I_{k}\bigr).
\end{equation}

\section{Orbit Bounds from Shifts, Scalars and Multipliers}
\label{sec:orbit-bounds}

Throughout this section, let \(\mathcal C\) be a repeated-root cyclic
code of length \(N\) and dimension \(K\). We first derive the orbit
bound for shifts and scalars, and then explain why the usual Frobenius
substitution fails and compare two ways of adjoining multipliers.

\subsection{The baseline bound from shifts and scalar maps}

For \(H\leq\mathbb Z_N^*\), put
\[
\widetilde G(H)
:=\{\mathsf T_{a,A,\lambda}:
a\in H,\ A\in\mathbb Z_N,\ \lambda\in\mathbb F_q^*\}.
\]
These maps form a group by~\eqref{eq:multiplication}.
The identity is \(\mathsf T_{1,0,1}\), and the inverse is
\(\mathsf T_{a^{-1},-a^{-1}A,\lambda^{-1}}\).
The images of \(1\) and \(x\) are \(\lambda x^A\) and
\(\lambda x^{A+a}\), respectively, so they determine all three
parameters uniquely on \(R_N\). Hence
\begin{equation}\label{eq:ambient-order}
|\widetilde G(H)|=N(q-1)|H|.
\end{equation}
Whenever \(\widetilde G(H)\) stabilizes \(\mathcal C\), the restriction
homomorphism \(\operatorname{res}_{\mathcal C}:T\mapsto T|_{\mathcal C}\)
has image \(\widetilde G(H)|_{\mathcal C}\). The two groups have the
same orbits on \(\mathcal C\), even if the restriction has a nontrivial
kernel.

Taking \(H=\{1\}\) gives the baseline ambient group
\[
\widetilde G_0:=\widetilde G(\{1\})
=\langle\rho,\sigma_\lambda:\lambda\in\mathbb F_q^*\rangle,
\]
and the shifts commute with all scalar maps. Thus
\[
\widetilde G_0\cong C_N\times\mathbb F_q^*,\qquad
|\widetilde G_0|=N(q-1),
\]
where \(C_N\) is cyclic of order \(N\).
By~\eqref{eq:restriction}, \(G_0\) is the restriction of
\(\widetilde G_0\) to \(\mathcal C\). We use the notation \(B_{G_0}(\mathcal C)\) of \cref{res:orbit-principle}.

\begin{proposition}\label{res:basic-B0}
For \(0\leq A<N\) and \(\lambda\in\mathbb F_q^{*}\), one has
\[
\dim_{\mathbb F_q}\operatorname{Fix}_{\mathcal{C}}
\bigl(\mathsf T_{1,A,\lambda}\bigr)
{=\deg\gcd(h(x),\lambda x^A-1).}
\]
Consequently,
\[
B_{G_0}(\mathcal{C})=\frac{1}{N(q-1)}
\sum_{A=0}^{N-1}\sum_{\lambda\in\mathbb F_q^{*}}
\left(q^{\deg\gcd(h(x),\lambda x^A-1)}-1\right).
\]
Moreover,
$
s(\mathcal{C})\leq B_{G_0}(\mathcal{C})$, with equality if and only
if any two nonzero codewords of the same Hamming weight lie in the same
\(G_0\)-orbit.
\end{proposition}
\begin{proof}
Use the isomorphism \(\Phi\) in~\eqref{eq:A-Phi}.
For \([u(x)]\in\mathcal A\), we have
\[
(\mathsf T_{1,A,\lambda})(g(x)u(x))-g(x)u(x)
\equiv g(x)(\lambda x^A-1)u(x)\pmod{x^N-1}.
\]
Thus \(g(x)u(x)\) is fixed if and only if
\[
h(x)\mid(\lambda x^A-1)u(x).
\]
Define \(d(x)=\gcd(h(x),\lambda x^A-1)\) and
\[
h(x)=d(x)h_1(x),
\qquad
\lambda x^A-1=d(x)b_1(x),
\qquad
\gcd(h_1(x),b_1(x))=1.
\]
The fixedness condition becomes
\[
h(x)\mid(\lambda x^A-1)u(x)
\iff h_1(x)\mid b_1(x)u(x)
\iff h_1(x)\mid u(x).
\]
Then the fixed vectors correspond to the ideal
\(\langle h_1(x)\rangle/\langle h(x)\rangle\) in
\(\mathcal A\).  The map
\[
\mathbb F_q[x]/\langle d(x)\rangle
\longrightarrow \langle h_1(x)\rangle/\langle h(x)\rangle,
\qquad
[v(x)]\longmapsto[h_1(x)v(x)],
\]
is an \(\mathbb F_q\)-linear isomorphism.  Therefore the fixed space has
dimension \(\deg d(x)\).

The fixed space contains \(q^{\deg d(x)}\) codewords, so the number of fixed
nonzero codewords is \(q^{\deg d(x)}-1\).
Applying \cref{res:orbit-principle} to \(\widetilde G_0\) gives the
stated average, since \(\widetilde G_0\) and \(G_0\) have the same orbits
on \(\mathcal C\setminus\{0\}\). The equality criterion follows from
the same proposition.
\end{proof}

\begin{lemma}\label{res:basic-padic}
For \(1\le A<N\), put \(A=p^v u\) with \(v=v_p(A)\) and \(p\nmid u\).
For \(\lambda\in\mathbb F_q^*\), let \(\beta\in\mathbb F_q^*\) be the
unique element satisfying \(\beta^{p^v}=\lambda\). Then
\[
\lambda x^{A}-1=(\beta x^u-1)^{p^v},
\]
and
\begin{equation}\label{eq:basic-padic-degree}
\deg\gcd(h(x),\lambda x^{A}-1)
=\sum_{\substack{1\leq j\leq t\\ f_j(x)\mid\beta x^u-1}}
\min\{P-e_j,p^v\}\deg f_j(x).
\end{equation}
For \(A=0\), the fixed-space dimension is \(K\) if \(\lambda=1\)
and zero otherwise, since
\[
\operatorname{Fix}_{\mathcal C}(\sigma_\lambda)
=\{c\in\mathcal C:(\lambda-1)c=0\}
=\begin{cases}\mathcal C,&\lambda=1,\\\{0\},&\lambda\ne1.\end{cases}
\]
\end{lemma}
\begin{proof}
Since the map \(z\mapsto z^{p^v}\) is an automorphism of \(\mathbb F_q\),
there is a unique \(\beta\in\mathbb F_q^{*}\) such that
\(\beta^{p^v}=\lambda\).  Then
\[
(\beta x^u-1)^{p^v}
=\beta^{p^v}x^{up^v}-1
=\lambda x^{A}-1.
\]
Since \(p\nmid u\) and \(\beta\ne0\), we have
\(\gcd(\beta x^u-1,\beta u x^{u-1})=1\).
Thus \(\beta x^u-1\) is square-free.

Consequently, the multiplicity of \(f_j(x)\) in \(\beta x^u-1\) is one if
\(f_j(x)\mid\beta x^u-1\), and is zero otherwise.  Its multiplicity in
\((\beta x^u-1)^{p^v}\) is \(p^v\) or zero, respectively.  By~\eqref{eq:mj}, it follows that
\begin{equation}\label{eq:basic-padic-gcd}
\gcd(h(x),\lambda x^{A}-1)
=\prod_{\substack{1\leq j\leq t\\
f_j(x)\mid\beta x^u-1}}
f_j(x)^{\min\{P-e_j,p^v\}}.
\end{equation}
Taking degrees in \eqref{eq:basic-padic-gcd} yields the degree formula
in \eqref{eq:basic-padic-degree}.
\end{proof}

Substituting the degree formula in \cref{res:basic-padic} into the
orbit-count formula in \cref{res:basic-B0} gives an explicit expression for
\(B_{G_0}(\mathcal C)\).  This expression depends only on the multiplicities
\(P-e_j\), the degrees \(\deg f_j(x)\) and the conditions
\(f_j(x)\mid\beta x^u-1\).  Thus \(B_{G_0}(\mathcal C)\) counts the orbits under
cyclic shifts and nonzero scalar multiplications and provides the comparison
value for the multiplier actions considered below.
\subsection{Stabilizing multiplier actions}
\label{sec:direction-n002}

By Section~\ref{sec:monomial-operators}, \(\mu_q\) is not a coordinate permutation since \(p\mid N\). We show that \(\mu_q\) fails to preserve Hamming
weight on every nonzero cyclic code of length \(N\), and then construct
a weight-preserving replacement.

\subsubsection{Replacing the Frobenius substitution by a CRT lift}

Set \(d_0=\gcd(q,N)=p^{\min(r,s)}>1\), \(L=N/d_0\), and
\(q_0=q/d_0\). The index map
\[
\varphi_q:\mathbb Z_N\longrightarrow\mathbb Z_N,\qquad
i\longmapsto qi\bmod N
\]
is not injective. Since \(\gcd(q_0,L)=1\), for each \(0\le t<L\)
there is a unique \(i_t\in\{0,\ldots,L-1\}\) satisfying
\(q_0i_t\equiv t\pmod L\).
{The fiber over \(d_0t\) is
\[
F_t=\varphi_q^{-1}(d_0t)
=\{i\in\mathbb Z_N:qi\equiv d_0t\pmod N\}
=\{i_t+kL:0\leq k<d_0\}.
\]}

\begin{proposition}\label{res:n013-T1}
{Let \(c(x)=\sum_{i=0}^{N-1}c_ix^i\) and
\(\mu_q(c(x))=\sum_{j=0}^{N-1}y_jx^j\). Then \(y_j=0\) if \(d_0\nmid j\), and
\[
y_{d_0t}=\sum_{i\in F_t}c_i=\sum_{k=0}^{d_0-1}c_{i_t+kL},
\qquad 0\le t<L.
\]}
Consequently, in \(R_N\) we have
\[
\begin{aligned}
\operatorname{im}\mu_q
&=\operatorname{span}_{\mathbb F_q}\{x^{d_0t}:0\leq t<L\},\\
\ker\mu_q
&=\left\{c(x)\in R_N:\sum_{i\in F_t}c_i=0
          \text{ for all }0\leq t<L\right\}
 =\langle x^L-1\rangle.
\end{aligned}
\]
In particular,
\[
\dim_{\mathbb F_q}\operatorname{im}\mu_q=L,\qquad
\dim_{\mathbb F_q}\ker\mu_q=N-L.
\]
\end{proposition}
\begin{proof}

Since \(x^N=1\) in \(R_N\), the coefficient \(y_j\) is the sum of
the coefficients \(c_i\) for which \(qi\equiv j\pmod N\).
This congruence has a solution if and only if \(d_0\mid j\).
For \(j=d_0t\), dividing by \(d_0\) gives
\begin{equation}\label{eq:Ft}
q_0i\equiv t\pmod L.
\end{equation}
Its solutions modulo \(N\) are precisely the elements of \(F_t\).

Eq.~\eqref{eq:Ft} shows that the image of \(\mu_q\) is
supported on the \(L\) positions \(d_0t\), \(0\le t<L\).
The fibers \(F_t\) partition \(\{0,\ldots,N-1\}\).

Conversely, given \(a_0,\ldots,a_{L-1}\in\mathbb F_q\), set
\(c_{i_t}=a_t\) for each \(t\) and set all other coefficients to zero.
Then
\[
\mu_q(c(x))=\sum_{t=0}^{L-1}a_t x^{d_0t}.
\]
Thus \(\operatorname{im}\mu_q\) is the span of the \(L\) distinct
monomials \(x^{d_0t}\) and has dimension \(L\).
The kernel is given by the vanishing of the fiber sums.
By the rank--nullity theorem,
\(\dim_{\mathbb F_q}\ker\mu_q=N-L\).
Since \(qL=(q/d_0)N\), we have \(\mu_q(x^L-1)=x^{qL}-1=0\) in \(R_N\).
Thus \(\langle x^L-1\rangle\subseteq\ker\mu_q\).
As \(L\mid N\), \(x^L-1 \mid x^N-1\), so this
ideal also has dimension \(N-L\). Hence the two ideals coincide.
\end{proof}

\begin{corollary}\label{res:n013-frobenius-properties}
For any $c(x)\in R_N$,
we have $\operatorname{wt}_H(\mu_q(c(x)))\leq \operatorname{wt}_H(c(x))$,
with equality if and only if the support of \(c(x)\)
meets each set \(F_t\) in at most one coordinate.  In particular,
\[
c_0(x)=1-x^{N/d_0}
\]
has weight \(2\), whereas \(\mu_q(c_0(x))=0\). Thus \(\mu_q\) is not
a Hamming isometry.
\end{corollary}
\begin{proof}
For each \(0\leq t<L\), set
\[
r_t:=|\operatorname{supp}(c(x))\cap F_t|,
\qquad
s_t:=\sum_{i\in F_t}c_i.
\]
Since the fibers \(F_t\) partition the coordinate positions, we have
$
\operatorname{wt}_H(c(x))=\sum_{t=0}^{L-1}r_t.
$
By \cref{res:n013-T1}, \(s_t\) is the coefficient of \(x^{d_0t}\)
in \(\mu_q(c(x))\). Hence
\[
\operatorname{wt}_H(\mu_q(c(x)))
=|\{t:s_t\ne0\}|.
\]
Since \(s_t\ne0\) implies \(r_t>0\),
\[
\operatorname{wt}_H(\mu_q(c(x)))
=|\{t:s_t\ne0\}|
\le |\{t:r_t>0\}|
\le \sum_{t=0}^{L-1}r_t
=\operatorname{wt}_H(c(x)).
\]
Equality in the second inequality holds if and only if \(r_t\le1\)
for every \(t\). In that case, \(s_t\ne0\) precisely when \(r_t=1\),
so equality also holds in the first inequality.

Finally, \(0<L<N\) and \(qL=(q/d_0)N\). Thus \(c_0(x)\) has weight
two and \(\mu_q(c_0(x))=1-x^{qL}=0\) in \(R_N\). Consequently,
\[
\operatorname{wt}_H(\mu_q(c_0(x)))=0<2=\operatorname{wt}_H(c_0(x)).
\]\qedhere
\end{proof}

Since \(1-x^L\) need not belong to \(\mathcal C\), we now determine
the kernel of \(\mu_q\) on \(\mathcal C\).

\begin{theorem}\label{res:n013-T2}
Let \(\mathcal C\) be a nonzero cyclic code with generator polynomial
\(g(x)\) as in~\eqref{eq:generator}, and put \(k=P/d_0\). Then
\[
\ker(\mu_q|_{\mathcal C})
=\left\langle\prod_{j=1}^t f_j(x)^{\max\{e_j,k\}}\right\rangle,
\qquad
\dim_{\mathbb F_q}\ker(\mu_q|_{\mathcal C})
=\sum_{j=1}^t\bigl(P-\max\{e_j,k\}\bigr)\deg f_j(x).
\]
Consequently, \(\mu_q(\mathcal C)\subsetneq\mathcal C\), and
\(\mu_q|_{\mathcal C}\) is neither a code automorphism nor a Hamming
isometry.
\end{theorem}
\begin{proof}
For every \(c(x)\in\mathcal C\), we have
\(\mu_q(c(x))=c(x)^q\in\mathcal C\) since \(\mathcal C\) is an ideal
of \(R_N\). By \cref{res:n013-T1},
\[
\ker(\mu_q|_{\mathcal C})
=\mathcal C\cap\ker\mu_q
=\langle g(x)\rangle\cap\langle x^L-1\rangle
=\langle\operatorname{lcm}(g(x),x^L-1)\rangle.
\]
Indeed, since both generators divide \(x^N-1\), a residue class lies
in the intersection if and only if its polynomial representative is
divisible by their least common multiple.
Since \(L=nk\) and \(k=p^{\max\{s-r,0\}}\), \eqref{eq:squarefree} gives
\[
x^L-1=(x^n-1)^k=\prod_{j=1}^t f_j(x)^k.
\]
It follows that \(f_j(x)\) occurs in the least common multiple with
exponent \(\max\{e_j,k\}\). The dimension formula follows by subtracting
the degree of this generator from \(N=P\sum_{j=1}^t\deg f_j(x)\).

Since \(\mathcal C\ne\{0\}\), we have \(e_j<P\) for some \(j\).
As \(k<P\), the corresponding summand is positive. Hence
\(\mu_q|_{\mathcal C}\) has a nonzero kernel, so its image is a proper
subspace of \(\mathcal C\) and it maps a nonzero codeword to zero.
\end{proof}

\begin{example}\label{res:n013-T3}
Let \(P=p^s\) with \(s\geq2\) and consider the repeated-root cyclic code
\(\mathcal C_s=\langle(x-1)^2\rangle\) in
\(R_P=\mathbb F_p[x]/\langle x^P-1\rangle\).
Here \(x^P-1=(x-1)^P\) and \(k=P/p=p^{s-1}\geq2\).
By \cref{res:n013-T2},
\[
\ker(\mu_p|_{\mathcal C_s})=\langle(x-1)^{P/p}\rangle,
\qquad
\dim_{\mathbb F_p}\ker(\mu_p|_{\mathcal C_s})=P-P/p.
\]
In particular, \(1-x^{P/p}=-(x-1)^{P/p}\) is a codeword of weight
two annihilated by \(\mu_p\).
\end{example}

We now use the canonical lift \(b\) from~\eqref{eq:b},
taking its representative \(1\le b<N\).
Let \(\overline{\mathbb F}_q\) be an algebraic closure of \(\mathbb F_q\).
For \(\alpha\in\overline{\mathbb F}_q\) with \(\alpha^n=1\) and
\(c(x)\in R_N\), choose a representative
\(\widetilde c(x)\in\mathbb F_q[x]\) and set
\[
\nu_\alpha(c(x))
:=\min\bigl\{P,\operatorname{ord}_{x-\alpha}(\widetilde c(x))\bigr\},
\]
where \(\operatorname{ord}_{x-\alpha}(\widetilde c(x))\) is the multiplicity
of \(x-\alpha\) in \(\widetilde c(x)\), with
\(\operatorname{ord}_{x-\alpha}(0)=\infty\).  The definition is independent
of the representative because \((x-\alpha)^P \mid x^N-1=(x^n-1)^P\).

\begin{theorem}\label{res:n002-T1}
The multiplier \(\mu_b\) is a weight-preserving \(\mathbb F_q\)-algebra
automorphism of \(R_N\) that stabilizes every cyclic code of length \(N\).
For each \(c(x)\in R_N\) and every \(n\)th root of unity \(\alpha\),
\[
\nu_\alpha(\mu_b(c(x)))=\nu_{\alpha^b}(c(x)).
\]
\end{theorem}

\begin{proof}
By Section~\ref{sec:monomial-operators}, \(\mu_b\) is a
weight-preserving \(\mathbb F_q\)-algebra automorphism of \(R_N\)
with inverse \(\mu_{b^{-1}}\).

Over \(\overline{\mathbb F}_q\), we have
\[
x^N-1=(x^n-1)^P
=\prod_{\alpha^n=1}(x-\alpha)^P.
\]
Fix an \(n\)-th root of unity \(\alpha\). The multiplicity identity is
immediate for the zero polynomial. Otherwise, let \(m\) be the multiplicity
of \(\widetilde c(x)\) at \(\alpha^b\). Put
\(\widetilde c(y)=(y-\alpha^b)^m u(y)\) with \(u(\alpha^b)\ne0\).
Substitution of \(y=x^b\) yields
\[
\widetilde c(x^b)=(x^b-\alpha^b)^m u(x^b).
\]
Since \(b\equiv1\pmod P\), we have \(p\nmid b\) and
\(b\alpha^{b-1}\ne0\). Thus \(x^b-\alpha^b\) has a simple zero at \(\alpha\).
 Hence substitution preserves the multiplicity, and
truncation at \(P\) yields
\[
\nu_\alpha(\mu_b(c(x)))=\nu_{\alpha^b}(c(x)).
\]

The roots of each \(f_j(x)\) form a single \(q\)-Frobenius orbit.
As \(\alpha^b=\alpha^q\), the map \(\alpha\mapsto\alpha^b\) permutes
these roots. Since
\(\mathcal C=\langle\prod_{j=1}^t f_j(x)^{e_j}\rangle\), a
polynomial \(c(x)\in R_N\) belongs to \(\mathcal C\) if and only if
\[
\nu_\alpha(c(x))\geq e_j
\]
for every \(j\) and every root \(\alpha\) of \(f_j(x)\).
The identity
\(\nu_\alpha(\mu_b(c(x)))=\nu_{\alpha^b}(c(x))\) permutes these inequalities
within the root set of each \(f_j(x)\).  Therefore,
\[
c(x)\in \mathcal{C}
\Longleftrightarrow
\mu_b(c(x))\in \mathcal{C}.
\]
Since \(\mu_b\) is bijective, this yields
\(\mu_b(\mathcal C)=\mathcal C\).
\end{proof}

\subsubsection{The canonical lifted-multiplier bound}

By \cref{res:n002-T1}, we may adjoin \(\mu_b\) to the baseline group. Put
\[
\widetilde G_1:=\widetilde G(\langle b\rangle),
\qquad
G_1=\left.\widetilde G_1\right|_{\mathcal C},
\qquad
o_b:=\operatorname{ord}_N(b).
\]
Since \(\langle b\rangle=\{b^u:0\le u<o_b\}\), it follows from
\eqref{eq:T} that every element of \(\widetilde G_1\)
can be written uniquely as
\[
\mathsf T_{b^u,A,\lambda}
=\rho^A\sigma_\lambda\mu_{b^u}
=\lambda\rho^A\mu_b^u,
\]
where \(0\le u<o_b\), \(A\in\mathbb Z_N\), and
\(\lambda\in\mathbb F_q^*\). The second equality follows from the
\(\mathbb F_q\)-linearity of \(\rho^A\) and the fact that iterating
the substitution \(x\mapsto x^b\) gives
\[
\mu_b^u(c(x))=c(x^{b^u})=\mu_{b^u}(c(x))
\qquad\text{for every }c(x)\in R_N.
\]
By~\eqref{eq:ambient-order}, \(|\widetilde G_1|=o_b N(q-1)\).

By~\eqref{eq:A-Phi}, the images of the standard basis
\(1,x,\ldots,x^{K-1}\) of \(\mathcal A\) form the basis
\[
v_i=x^ig(x),\qquad 0\leq i<K,
\]
{of \(\mathcal C\). For any \(a\in A_{\mathcal C}\) as in~\eqref{eq:MC}, put
\(\mathsf T_{a,A,\lambda}(v_i)=\sum_{j=0}^{K-1}m_{ji}v_j\).
Let \(M_{a,A,\lambda}=(m_{ji})\) be the matrix of the restriction to
\(\mathcal C\) in this basis. Set
\begin{equation}\label{eq:global-fixed-dim}
D_{a,A,\lambda}:=\dim\operatorname{Fix}_{\mathcal C}(\mathsf T_{a,A,\lambda})
=K-\operatorname{rank}(M_{a,A,\lambda}-I_K).
\end{equation}}

\begin{corollary}\label{res:n002-T3}
The number of nonzero \(G_1\)-orbits is
\begin{equation}\label{eq:BG1-orbit-formula}
B_{G_1}(\mathcal{C})=
\frac1{o_b N(q-1)}
\sum_{u=0}^{o_b-1}\sum_{A\in\mathbb Z_N}
\sum_{\lambda\in\mathbb F_q^*}
\left(q^{D_{b^u,A,\lambda}}-1\right).
\end{equation}
Consequently,
$
s(\mathcal{C})\le B_{G_1}(\mathcal{C})
\le B_{G_0}(\mathcal{C}).
$
Equality in the first inequality holds if and only if any two
nonzero codewords of the same weight belong to the same \(G_1\)-orbit.
\end{corollary}
\begin{proof}
Apply \cref{res:orbit-principle} to the action of \(\widetilde G_1\)
on \(\mathcal C\). The ambient group and its image \(G_1\) have identical
orbits. Substituting \(a=b^u\) in~\eqref{eq:global-fixed-dim} gives
the fixed-space dimensions in~\eqref{eq:BG1-orbit-formula}, and the
proposition also gives the equality criterion. Finally, each \(G_1\)-orbit
is a union of \(G_0\)-orbits since \(G_0\le G_1\).
\end{proof}

\subsubsection{The full multiplier stabilizer and code-dependent improvement}

The exponents of the multipliers in \(\widetilde G_1\) form
the subgroup \(\langle b\rangle\) of \(\mathbb Z_N^*\).
Adjoining all multipliers that stabilize \(\mathcal C\) cannot increase
the orbit count. The decrease is strict precisely when two distinct
\(G_1\)-orbits merge. The enlarged group need not be the full monomial
automorphism group.

Fix a primitive \(n\)-th root of unity \(\zeta\) in
\(\overline{\mathbb F}_q\). For
\(u\in\mathbb Z_n\), define
\[
\Gamma_u:=\{q^iu\bmod n:i\ge0\}.
\]
Let
\[
\mathcal Q:=\{\Gamma_u:u\in\mathbb Z_n\}
\]
be the set of distinct \(q\)-cyclotomic cosets modulo \(n\).  For each
\(\Gamma\in\mathcal Q\), put
\[
f_\Gamma(x):=\prod_{v\in\Gamma}(x-\zeta^v).
\]
Using the factorization indexed by \(\mathcal Q\), express the
generator polynomial as
\[
g(x)=\prod_{\Gamma\in\mathcal Q}f_\Gamma(x)^{e_\Gamma},
\qquad 0\leq e_\Gamma\leq P.
\]
Thus \(e_\Gamma\) is the multiplicity assigned to the irreducible factor
\(f_\Gamma(x)\). Equivalently, if \(f_\Gamma(x)=f_j(x)\), then
\(e_\Gamma=e_j\).  For a unit \(\nu\) modulo \(n\), put
\[
\nu\Gamma=\{\nu v\bmod n:v\in\Gamma\}.
\]
Define
\[
S_e=
\left\{\nu\in\mathbb Z_n^*:
e_{\nu\Gamma}=e_\Gamma\ \text{for every }\Gamma\in\mathcal Q\right\}.
\]
Let
\[
\pi:\mathbb Z_N^*
\longrightarrow\mathbb Z_n^*
\]
be reduction modulo \(n\), and recall \(A_{\mathcal C}\)
from~\eqref{eq:MC}.

\begin{proposition}\label{res:n005-T1}
For \(a\in\mathbb Z_N^*\), the primary exponent of
\(\mu_a(\mathcal{C})\) at \(\Gamma\) is
\(e_{\pi(a)\Gamma}\), where \(\pi(a)=a\bmod n\).  Consequently,
\[
A_{\mathcal{C}}=\pi^{-1}(S_e),
\qquad
|A_{\mathcal{C}}|=\varphi(P)|S_e|.
\]
\end{proposition}
\begin{proof}
Choose the representative \(1\le a<N\). By
Section~\ref{sec:monomial-operators}, \(\mu_a\) is an automorphism of \(R_N\).

Because \(p\mid N\) and \(\gcd(a,N)=1\), \(p\nmid a\).  Thus, for
every \(n\)-th root of unity \(\alpha\), the derivative of \(x\mapsto x^a\)
at \(\alpha\) is
\[
a\alpha^{a-1}\ne0,
\]
since \(\alpha\ne0\).  The same local argument as in \cref{res:n002-T1}
 gives
\[
\nu_\alpha(\mu_a(c(x)))=\nu_{\alpha^a}(c(x)).
\]
If \(\alpha=\zeta^u\), then \(\zeta^{au}=\zeta^{\pi(a)u}\), because
\(\zeta^n=1\).  Hence
\[
\nu_{\zeta^u}(\mu_a(c(x)))
=\nu_{\zeta^{\pi(a)u}}(c(x)).
\]

Since
$
\mathcal C=
\left\langle\prod_{\Gamma\in\mathcal Q}
f_\Gamma(x)^{e_\Gamma}\right\rangle$, we have
\[
c(x)\in\mathcal C
\quad\Longleftrightarrow\quad
\nu_{\zeta^v}(c(x))\geq e_\Gamma
\quad\text{for every \(\Gamma\in\mathcal Q\) and every \(v\in\Gamma\)}.
\]
Let \(c_a(x)=\mu_a(c(x))\).  Since \(\mu_a\) is bijective, the preceding
multiplicity identity shows that
\[
c_a(x)\in\mu_a(\mathcal C)
\quad\Longleftrightarrow\quad
\nu_{\zeta^u}(c_a(x))\geq e_{\pi(a)\Gamma}
\quad\text{for every \(\Gamma\in\mathcal Q\) and every \(u\in\Gamma\)}.
\]
Thus the primary exponent of \(\mu_a(\mathcal C)\) at \(\Gamma\) is exactly
\(e_{\pi(a)\Gamma}\).  Consequently,
\[
\begin{aligned}
\mu_a(\mathcal C)=\mathcal C
&\quad\Longleftrightarrow\quad
e_{\pi(a)\Gamma}=e_\Gamma
\quad\text{for every \(\Gamma\in\mathcal Q\)}\\
&\quad\Longleftrightarrow\quad
\pi(a)\in S_e.
\end{aligned}
\]
By the definitions of \(A_{\mathcal C}\) and \(S_e\), this proves
\(A_{\mathcal C}=\pi^{-1}(S_e)\).

Under the isomorphism~\eqref{eq:crt-units}, the reduction map
\(\pi\) is the projection onto the second factor. Hence
\[
\ker\pi\cong\mathbb Z_P^*,
\qquad |\ker\pi|=\varphi(P).
\]
Therefore, every element of \(S_e\) has \(\varphi(P)\) preimages under \(\pi\),
and
\[
|A_{\mathcal C}|=|\pi^{-1}(S_e)|=\varphi(P)|S_e|.
\]\qedhere
\end{proof}

If \(a,a'\in A_{\mathcal C}\) satisfy \(\pi(a)=\pi(a')\), then
they induce the same permutation of the \(q\)-cyclotomic cosets modulo \(n\).
However, when \(a\ne a'\) modulo \(N\), the coordinate permutations
\(i\mapsto ai\pmod N\) and \(i\mapsto a'i\pmod N\) are distinct.
Thus counting the ambient transformations requires all lifts in
\(A_{\mathcal C}\), even though their action on the factors depends
only on their reductions modulo \(n\).

Adjoining all multipliers that stabilize \(\mathcal C\) to
\(\widetilde G_0\) gives the ambient group
\[
\widetilde G_{\mathcal C}:=\widetilde G(A_{\mathcal C}).
\]

\begin{proposition}
\label{res:n005-group-structure}
The group \(\widetilde G_{\mathcal C}\) has order \(N(q-1)|A_{\mathcal C}|\).
Let \(\operatorname{res}_{\mathcal C}:\widetilde G_{\mathcal C}\to
G_{\mathcal C}\) be the surjective restriction homomorphism.
Put
$
\mathcal K_{\mathcal C}
:=\ker({\operatorname{res}_{\mathcal C}}).
$
Then
\[
G_{\mathcal{C}}\cong\widetilde G_{\mathcal{C}}/\mathcal K_{\mathcal{C}},\qquad
|G_{\mathcal{C}}|=\frac{N(q-1)|A_{\mathcal{C}}|}{|\mathcal K_{\mathcal{C}}|}.
\]
\end{proposition}
\begin{proof}
Since \(S_e\) is the stabilizer of the multiplicity function
\(\Gamma\mapsto e_\Gamma\), it is a subgroup of \(\mathbb Z_n^*\).
By \cref{res:n005-T1}, \(A_{\mathcal C}=\pi^{-1}(S_e)\) is a subgroup
of \(\mathbb Z_N^*\). Its ambient group has the asserted order by
\eqref{eq:ambient-order}. The first isomorphism theorem and the
order formula for quotient groups~\cite[Secs.~3.2--3.3]{dummit-foote-abstract-algebra}
give
\[
G_{\mathcal C}\cong
\widetilde G_{\mathcal C}/\mathcal K_{\mathcal C},
\qquad
|G_{\mathcal C}|=\frac{|\widetilde G_{\mathcal C}|}
{|\mathcal K_{\mathcal C}|}
=\frac{N(q-1)|A_{\mathcal C}|}{|\mathcal K_{\mathcal C}|}.
\]
\end{proof}

We now apply~\eqref{eq:global-fixed-dim} to all \(a\in A_{\mathcal C}\).

\begin{theorem}\label{res:n005-T2}
The number of \(G_{\mathcal C}\)-orbits on
\(\mathcal C\setminus\{0\}\) is
\[
B_{G_{\mathcal C}}(\mathcal C)=
\frac{1}{N(q-1)|A_{\mathcal C}|}
\sum_{a\in A_{\mathcal C}}\sum_{A\in\mathbb Z_N}
\sum_{\lambda\in\mathbb F_q^*}
\left(q^{D_{a,A,\lambda}}-1\right),
\]
and
\[
s(\mathcal C)\le B_{G_{\mathcal C}}(\mathcal C)
\le B_{G_1}(\mathcal C)\le B_{G_0}(\mathcal C).
\]
Moreover, \(s(\mathcal C)=B_{G_{\mathcal C}}(\mathcal C)\) if and only if
any two nonzero codewords of the same Hamming weight belong to the same
\(G_{\mathcal C}\)-orbit.
\end{theorem}
\begin{proof}
By \cref{res:n005-group-structure} and~\eqref{eq:multiplication}, the triples
\((a,A,\lambda)\in A_{\mathcal C}\times\mathbb Z_N\times\mathbb F_q^*\)
enumerate \(\widetilde G_{\mathcal C}\) without repetition.
Applying \cref{res:orbit-principle} with the dimensions
in~\eqref{eq:global-fixed-dim} gives the displayed average, since
restriction to \(\mathcal C\) does not change the orbits.

The cyclic shifts and nonzero scalar maps preserve Hamming weight, and each
\(\mu_a\), with \(a\in A_{\mathcal C}\subseteq\mathbb Z_N^*\),
is a coordinate permutation. Hence every \(G_{\mathcal C}\)-orbit
on \(\mathcal C\setminus\{0\}\) lies in a single weight class, which gives
\[
s(\mathcal C)\leq B_{G_{\mathcal C}}(\mathcal C).
\]
Equality holds if and only if any two nonzero codewords of the
same Hamming weight lie in the same \(G_{\mathcal C}\)-orbit.

For every \(\Gamma\in\mathcal Q\),
\[
\pi(b)\Gamma=q\Gamma=\Gamma
\quad\Longrightarrow\quad b\in A_{\mathcal C}
\quad\Longrightarrow\quad G_0\subseteq G_1\subseteq G_{\mathcal C}.
\]
Consequently, each \(G_{\mathcal C}\)-orbit is a union of \(G_1\)-orbits,
and each \(G_1\)-orbit is a union of \(G_0\)-orbits.  Hence the corresponding
orbit counts satisfy
\[
B_{G_{\mathcal C}}(\mathcal C)\le B_{G_1}(\mathcal C)\le B_{G_0}(\mathcal C).
\]
If \(\mathcal C=\{0\}\), each of these orbit counts is zero.
\end{proof}

Table~\ref{tab:multiplier-groups} summarizes how the choice of the
exponent subgroup \(H\) determines the group acting on \(\mathcal C\)
and the corresponding orbit bound.

\begin{table}[!t]
\caption{Multiplier Groups and Upper Bounds on the Number of Nonzero Weights}
\label{tab:multiplier-groups}
\centering
\begingroup%
\ifdefined\XeTeXversion
  \def\MGsans{\fontencoding{TU}\fontfamily{lmss}\selectfont}%
\else
  \let\MGsans\sffamily
\fi
\noindent\begin{tikzpicture}[
    x=1pt,y=-1pt,inner sep=0pt,outer sep=0pt,
    every node/.style={text=black,font=\normalsize},
    rowtitle/.style={anchor=west,font=\MGsans\small},
    coltitle/.style={font=\MGsans\bfseries\small,text=black},
    ambient/.style={draw=black!75,fill=black!7,rounded corners=2pt,
      line width=.55pt,minimum width=78pt,minimum height=21pt},
    induced/.style={draw=black!75,fill=white,rounded corners=2pt,
      line width=.55pt,minimum width=78pt,minimum height=21pt},
    bound/.style={text=black,font=\large}]
  \draw[black,line width=1.05pt] (0,0)--(480,0);
  \node[rowtitle,font=\MGsans\bfseries\small,text=black] at (8,13.4) {Construction};
  \node[coltitle] at (184,13) {Shifts and scalars};
  \node[coltitle] at (303,13) {Canonical lift};
  \node[coltitle] at (420,13) {Full multiplier stabilizer};
  \draw[black!55,line width=.45pt] (0,26)--(480,26);
  \node[rowtitle] at (8,40) {Exponent subgroup \(H\)};
  \node[rowtitle] at (8,65) {Group \(\widetilde G(H)\) on \(R_N\)};
  \node[rowtitle,text=black] at (8,89)
       {\(\operatorname{res}_{\mathcal C}:T\mapsto T|_{\mathcal C}\)};
  \node[rowtitle] at (8,113) {Induced group on \(\mathcal C\)};
  \node at (184,40) {\(\{1\}\)};
  \node at (303,40) {\(\langle b\rangle\)};
  \node at (420,40) {\(A_{\mathcal C}\)};
  \foreach \pos/\idx in {184/0,303/1,420/{\mathcal C}}{
    \node[ambient] at (\pos,65) {\(\widetilde G_{\idx}\)};
    \node[induced] at (\pos,113) {\(G_{\idx}\)};
    \draw[black,line width=.7pt] (\pos,77.5)--(\pos,100);
    \foreach \tip in {96,100}{
      \draw[black,line width=.7pt,line join=round]
      (\pos-2.7,\tip-3.7)--(\pos,\tip)--(\pos+2.7,\tip-3.7);
    }
  }
  \foreach \pos in {243.5,361.5}{
    \foreach \level in {40,65,113}{
      \node at (\pos,\level) {\(\leq\)};
    }
  }
  \fill[black!10] (0,133) rectangle (480,161);
  \draw[black,line width=.55pt] (0,133)--(480,133);
  \node[rowtitle,font=\MGsans\bfseries\small,text=black] at (8,147.35) {Orbits on \(\mathcal C\setminus\{0\}\)};
  \node[bound] at (184,147) {\(B_{G_0}(\mathcal C)\)};
  \node[bound] at (303,147) {\(B_{G_1}(\mathcal C)\)};
  \node[bound] at (420,147) {\(B_{G_{\mathcal C}}(\mathcal C)\)};
  \foreach \pos in {243.5,361.5}{
    \node[bound] at (\pos,147) {\(\geq\)};
  }
  \draw[black,line width=1.05pt] (0,161)--(480,161);
  \node[anchor=north west,text width=475pt,align=left,font=\footnotesize]
    at (2.5,169) {\textit{Note.} The symbol ``\(\leq\)'' denotes subgroup inclusion.
    Each vertical arrow is a surjective restriction map that preserves the orbits on
    \(\mathcal C\setminus\{0\}\). Enlarging \(H\) can merge orbits of the same
    weight, so the upper bounds on \(s(\mathcal C)\) in the last row cannot increase.};
\end{tikzpicture}%
\endgroup%
\end{table}

\hspace*{0pt}The orbit averages for \(G_1\) and \(G_{\mathcal C}\)
both involve the fixed-subcode dimensions \(D_{d,A,\lambda}\),
where \(d\) denotes the multiplier exponent.\hspace*{0pt}
The global computation in~\eqref{eq:global-fixed-dim} uses a
\(K\times K\) matrix. We next decompose the fixed space along the
cycles of the primary components. This leads to an arithmetic formula
for the canonical lift and a local matrix formula for arbitrary
stabilizing multipliers.

\section{Primary Fixed Spaces and Lifting Obstructions}
\label{sec:primary-fixed-spaces}
With the notation of~\eqref{eq:mj} and~\eqref{eq:A-Phi},
the CRT in~\eqref{eq:crt-polynomials} gives the isomorphism
\begin{equation}\label{eq:decom}
\chi:\mathcal A\longrightarrow\prod_{j\in J}\mathcal A_j,\qquad
[v(x)]\longmapsto\bigl(v(x)\bmod f_j(x)^{m_j}\bigr)_{j\in J}.
\end{equation}
We call the components indexed by \(J\) active.
With \(\Phi\) as in~\eqref{eq:A-Phi}, the change of coordinates
\(\chi\circ\Phi^{-1}\) preserves fixed-space dimensions under conjugation
but need not preserve Hamming weight.

We first describe how a stabilizing multiplier permutes the active components.
Fix \(d\in A_{\mathcal C}\) and take its representative in
\(\{1,\ldots,N-1\}\).
Exponentiation by \(d\) permutes the \(n\)-th roots of unity and commutes
with the \(q\)-Frobenius map. It therefore induces a permutation \(\pi_d\)
of \(\{1,\ldots,t\}\) characterized by
\begin{equation}\label{eq:factor-permutation}
f_k(\alpha)=0\ \Longrightarrow\ f_{\pi_d(k)}(\alpha^d)=0,
\qquad\text{equivalently}\qquad f_k(x)\mid f_{\pi_d(k)}(x^d).
\end{equation}
By \cref{res:n005-T1}, \(e_{\pi_d(k)}=e_k\), so \(m_{\pi_d(k)}=m_k\)
and \(\pi_d(J)=J\).

\subsection{Primary-cycle return maps and layer obstructions}

\begin{lemma}\label{lem:ax}
For \(d\in A_{\mathcal C}\), put \(a_d(x)=g(x^d)/g(x)\).
Then \(a_d(x)\in\mathbb F_q[x]\) and \(\gcd(a_d(x),h(x))=1\).
\end{lemma}
\begin{proof}
Let \(\alpha\) be a root of \(f_k(x)\). By~\eqref{eq:factor-permutation},
\(\alpha^d\) is a root of \(f_{\pi_d(k)}(x)\). Since \(d\in\mathbb Z_N^*\)
and \(p\mid N\), we have \(p\nmid d\) and
	\[
	d\alpha^{d-1}\ne0.
	\]
Thus the multiplicity of \(\alpha\) in \(g(x^d)\) equals the multiplicity
of \(\alpha^d\) in \(g(x)\), namely \(e_{\pi_d(k)}=e_k\).
This holds for each \(k\), so \(g(x)\mid g(x^d)\) and none of the
factors \(f_k(x)\) divides the quotient \(a_d(x)\). In particular,
	\[
	\gcd(a_d(x),h(x))=1.
	\]
\end{proof}

\begin{proposition}
\label{res:n012-transport}
For \(d\in A_{\mathcal C}\), \(0\le A<N\), and \(\lambda\in\mathbb F_q^*\),
the restriction of \(\mathsf T_{d,A,\lambda}\) to \(\mathcal C\)
corresponds to the \(\mathbb F_q\)-linear automorphism
\[
L_{d,A,\lambda}:=\Phi^{-1}\circ \mathsf T_{d,A,\lambda}\circ\Phi:
\mathcal A\longrightarrow\mathcal A,
\qquad
L_{d,A,\lambda}([v(x)])
=
[\lambda x^Aa_d(x)v(x^d)].
\]
For each \(k\in J\), the \(k\)th component of \(L_{d,A,\lambda}\) is induced by the
\(\mathbb F_q\)-linear isomorphism
\begin{equation}\label{eq:com-formu}
L_k:\mathcal A_{\pi_d(k)}\longrightarrow\mathcal A_k,\qquad
L_k([v(x)])=
[\lambda x^Aa_d(x)v(x^d)].
\end{equation}

\end{proposition}
\begin{proof}

For \(c(x)=g(x)v(x)\), the definition of
\(\mathsf T_{d,A,\lambda}\) gives
\[
\mathsf T_{d,A,\lambda}(c(x))=\lambda x^Ag(x^d)v(x^d)
=g(x)\bigl(\lambda x^Aa_d(x)v(x^d)\bigr).
\]
Applying \(\Phi^{-1}\) yields the displayed action of
\(L_{d,A,\lambda}\) on \(\mathcal A\).

To prove that \(L_k\) is well defined, suppose that \(v_1\) and
\(v_2\) represent the same class in \(\mathcal A_{\pi_d(k)}\). Since
\(m_{\pi_d(k)}=m_k\), we can write \(v_1-v_2=f_{\pi_d(k)}^{m_k}w\).
By~\eqref{eq:factor-permutation},
\[
f_k(x)^{m_k}\mid f_{\pi_d(k)}(x^d)^{m_k}
\mid v_1(x^d)-v_2(x^d).
\]
Multiplication by \(\lambda x^Aa_d(x)\) preserves this congruence.

The inverse substitution is induced by \(x\mapsto x^{d^{-1}}\),
where \(d^{-1}\) is the inverse of \(d\) modulo \(N\). Indeed, the
permutation for \(d^{-1}\) is \(\pi_d^{-1}\), and \(x^N=1\) in both
quotients because their defining polynomials divide \(x^N-1\).
Moreover, \(x\) is a unit in \(\mathcal A_k\), and so is \(a_d(x)\)
by \cref{lem:ax}. It follows that \(L_k\) is a linear isomorphism.

In particular, the root map sends the roots of \(f_k\) to those of
\(f_{\pi_d(k)}\), while substitution uses the input from
\(\mathcal A_{\pi_d(k)}\) to compute the output in \(\mathcal A_k\).
\end{proof}

Fix \(d\in A_{\mathcal C}\), \(A\in\mathbb Z_N\), and
\(\lambda\in\mathbb F_q^*\). We write \(L_j\) for the component map
in~\eqref{eq:com-formu}. If \(j_{i+1}=\pi_d(j_i)\), then
\(L_{j_i}:\mathcal A_{j_{i+1}}\to\mathcal A_{j_i}\).

\begin{theorem}\label{res:n012-T1}
For each cycle \(\mathcal O=(j_0,\ldots,j_{a-1})\) of \(\pi_d|_J\),
take \(j_{i+1}=\pi_d(j_i)\), \(j_a=j_0\), and define the return map
\[
R_{j_0}=L_{j_0}\circ L_{j_1}\circ\cdots\circ L_{j_{a-1}}.
\]
Then
\[
D_{d,A,\lambda}
=\dim_{\mathbb F_q}\operatorname{Fix}_{\mathcal A}(L_{d,A,\lambda})
=\sum_{\mathcal O}\dim_{\mathbb F_q}\ker(R_{j_0}-I_{\mathcal A_{j_0}}),
\]
where one representative \(j_0\) is chosen from each cycle.
\end{theorem}
\begin{proof}
By~\eqref{eq:A-Phi}, \(\Phi\) identifies the fixed space of
\(L_{d,A,\lambda}\) with the fixed subcode of \(\mathsf T_{d,A,\lambda}\).
Put \(v=(v_j)_{j\in J}\) via~\eqref{eq:decom}. On \(\mathcal O\),
the fixed-point equations in~\eqref{eq:com-formu} are
\[
v_{j_i}=L_{j_i}(v_{j_{i+1}}),\qquad 0\leq i<a.
\]
Composing around the cycle gives \(R_{j_0}(v_{j_0})=v_{j_0}\).
Conversely, each such \(v_{j_0}\) determines a unique solution on
\(\mathcal O\) by \(v_{j_{i+1}}=L_{j_i}^{-1}(v_{j_i})\) for
\(0\leq i<a-1\). Projection onto one component per cycle therefore gives
\[
\operatorname{Fix}_{\mathcal A}(L_{d,A,\lambda})
\cong\bigoplus_{\mathcal O}\ker(R_{j_0}-I_{\mathcal A_{j_0}}).
\]
Finally, taking dimensions proves the formula.
\end{proof}
Put \(U(x)=\lambda x^Aa_d(x)\). For \(j=j_0\) and \(a=|\mathcal O|\),
composition in~\eqref{eq:com-formu} gives
\[
R_j(v(x))=W(x)v(x^D)\pmod{f_j(x)^{m_j}},\qquad
D=d^a,\qquad W(x)=\prod_{i=0}^{a-1}U(x^{d^i}).
\]
Each factor in \(W\) is the image of a unit under a substitution
isomorphism. Thus \(W\) is a unit in \(\mathcal A_j\), and
\(\alpha\mapsto\alpha^D\) permutes the roots of \(f_j(x)\).

\begin{corollary}
\label{res:n012-universal-specialization}
Suppose \(d\equiv b^u\pmod N\) with \(0\le u<o_b\). Then \(\pi_d(j)=j\) for every
\(j\in J\) and
\[
\dim_{\mathbb F_q}\operatorname{Fix}_{\mathcal{C}}
(\lambda\rho^A\mu_b^u)
=
\sum_{j\in J}\dim_{\mathbb F_q}
\ker\bigl(L_j-I_{\mathcal A_j}\bigr).
\]
\end{corollary}
\begin{proof}
By \eqref{eq:b}, we have
$
d\equiv b^u\equiv q^u\pmod n.
$
For each root \(\alpha\) of \(f_j(x)\), we have
\(\alpha^d=\alpha^{q^u}\). Since the roots of \(f_j(x)\) form a single
orbit under the \(q\)-Frobenius map, \(\alpha^d\) is also a root of
\(f_j(x)\). It follows from the
definition of \(\pi_d\) that \(\pi_d(j)=j\) for every \(j\in J\).

Therefore, every cycle is a singleton and \(R_j=L_j\).
Since \(\mu_d=\mu_b^u\), the result follows from \cref{res:n012-T1}.
\end{proof}

To analyze the return maps in \cref{res:n012-T1}, we use
the chain rings and residue fields in~\eqref{eq:Rfr}.
Unless otherwise stated, dimensions and ranks in this subsection
are taken over \(\mathbb F_q\).
We identify the successive quotients with \(k\) via~\eqref{eq:quotient-id}.
The following lemma describes the operator induced on these quotients.

\begin{lemma}\label{res:local-layer-representation}
Let \(R:\mathcal R_{f,m}\to\mathcal R_{f,m}\) be given by
$
R(v(x))\equiv W(x)v(x^D)\pmod{f(x)^m},
$
where \(W(x)\in\mathcal R_{f,m}^{*}\), \(D\ge1\), \(p\nmid D\), and
\(\alpha\mapsto\alpha^D\) permutes the roots of \(f(x)\).  Define
\[
\eta(x)=\frac{f(x^D)}{f(x)}.
\]
Then \(\eta(x)\in\mathbb F_q[x]\),
\(\gcd(\eta(x),f(x))=1\) and the induced map on the \(r\)-th quotient is
\[
\overline R_r\bigl(\overline{z(x)}\bigr)
=\overline{W(x)}\,\overline{\eta(x)}^{\,r}
 \overline{z(x^D)}.
\]
\end{lemma}
\begin{proof}
  Since $\alpha\mapsto\alpha^D$ permutes the roots of $f(x)$, every root of $f(x)$ is a root of $f(x^D)$. As $x^n-1$ is square-free, $f(x)$ has distinct roots, so $f(x)\mid f(x^D)$ and $\eta(x)\in\mathbb F_q[x]$.

Differentiating $f(x^D)$ gives $Dx^{D-1}f'(x^D)$. Let \(\Omega_f\) be the set of roots of \(f(x)\) in an algebraic closure
of \(\mathbb F_q\).  For $\alpha\in\Omega_f$, $\alpha\neq0$ and $f'(\alpha^D)\neq0$ because $\alpha^D$ is a simple root. Hence $D\alpha^{D-1}f'(\alpha^D)\neq0$, so $\alpha$ is a simple root of $f(x^D)$. Thus $\eta(\alpha)\neq0$ for all $\alpha\in\Omega_f$, proving $\gcd(\eta(x),f(x))=1$.

Using $f(x^D)=f(x)\eta(x)$, we have
\[
R(f(x)^rz(x))=W(x)f(x^D)^rz(x^D)=f(x)^rW(x)\eta(x)^rz(x^D).
\]
Therefore, $R$ preserves $f(x)^r\mathcal R_{f,m}$ and $f(x)^{r+1}\mathcal R_{f,m}$. Reducing modulo $f(x)^{r+1}$ under the identification in~\eqref{eq:quotient-id} yields the formula for $\overline R_r$.
\end{proof}

Let \(R_r\) and \(K_r\) be as in~\eqref{eq:Kr}.
For \(0\le r<m\), let
\[
\tau_r:\mathcal R_{f,r+1}\longrightarrow\mathcal R_{f,r},
\qquad [v(x)]_{f^{r+1}}\longmapsto [v(x)]_{f^r},
\]
be the natural reduction map. We identify \(\ker\tau_r\) with \(k\) via
\[
\iota_r:k\longrightarrow\mathcal R_{f,r+1},
\qquad
\overline{z(x)}\longmapsto
f(x)^rz(x)\pmod{f(x)^{r+1}}.
\]

The obstruction map \(\theta_r\) in~\eqref{eq:theta} takes values in
\[
\operatorname{coker}(\overline R_r-I_k)
:=k/\operatorname{im}(\overline R_r-I_k).
\]

By the definition of \(R_r\) and \cref{res:local-layer-representation},
respectively, we have
\[
\tau_r R_{r+1}=R_r\tau_r,\qquad
R_{r+1}\iota_r=\iota_r\overline R_r.
\]
Thus both maps send fixed vectors to fixed vectors. In the exact
sequences below, we use the same symbols for their restrictions
\[
\tau_r:K_{r+1}\longrightarrow K_r,\qquad
\iota_r:\ker(\overline R_r-I_k)\longrightarrow K_{r+1}.
\]

\begin{theorem}\label{res:n012-T2}
For \(0\le r<m\), there is an exact sequence
\[
0\longrightarrow\ker(\overline R_r-I_k)
\xrightarrow{\ \iota_r\ } K_{r+1}
\xrightarrow{\ \tau_r\ } K_r
\xrightarrow{\ \theta_r\ }
\operatorname{coker}(\overline R_r-I_k),
\]
and hence
\[
0\longrightarrow\ker(\overline R_r-I_k)
\xrightarrow{\ \iota_r\ } K_{r+1}
\xrightarrow{\ \tau_r\ }\ker\theta_r
\longrightarrow0.
\]
Consequently,
\begin{equation}\label{eq:obstruction-recursion}
{\dim K_{r+1}=\dim K_r+\dim\ker(\overline R_r-I_k)
-\operatorname{rank}\theta_r.}
\end{equation}
\end{theorem}
\begin{proof}
Let \(y\in K_r\) and choose a lift
\(\widetilde y\in\mathcal R_{f,r+1}\).  Its defect is
\[
\delta(\widetilde y)
:=\bigl(R_{r+1}-I_{\mathcal R_{f,r+1}}\bigr)\widetilde y.
\]
Since \(R_r(y)=y\),
\(
\tau_r\bigl(\delta(\widetilde y)\bigr)
=(R_r-I_{\mathcal R_{f,r}})y=0.
\)
Then \(\delta(\widetilde y)\in\ker\tau_r=\operatorname{im}\iota_r\).
If the lift is replaced by
\(\widetilde y+\iota_r(\overline{z(x)})\), then its defect changes by
\[
\iota_r\bigl((\overline R_r-I_k)\overline{z(x)}\bigr).
\]
Under the identification \(\ker\tau_r\cong k\) induced by
\(\iota_r\), this change lies in
\(\operatorname{im}(\overline R_r-I_k)\).  Hence every lift of \(y\)
determines the same element \(\theta_r(y)\) of
\(\operatorname{coker}(\overline R_r-I_k)\).  Moreover, if
\(\widetilde y_1\) and \(\widetilde y_2\) are lifts of
\(y_1,y_2\in K_r\), respectively, then
\(a\widetilde y_1+b\widetilde y_2\) is a lift of \(ay_1+by_2\), and
\[
\delta(a\widetilde y_1+b\widetilde y_2)
=a\delta(\widetilde y_1)+b\delta(\widetilde y_2)
\]
for all \(a,b\in\mathbb F_q\).  Taking the corresponding classes in
\(\operatorname{coker}(\overline R_r-I_k)\) gives
\[
\theta_r(ay_1+by_2)=a\theta_r(y_1)+b\theta_r(y_2).
\]
Hence \(\theta_r\) is \(\mathbb F_q\)-linear.

It remains to verify exactness. Since \(\iota_r\) is injective and
\(R_{r+1}\iota_r=\iota_r\overline R_r\), a vector \(\iota_r(z)\)
with \(z\in k\) belongs to \(K_{r+1}\) if and only if
\(\overline R_r(z)=z\). As \(\iota_r(k)=\ker\tau_r\), we obtain
\[
\iota_r\bigl(\ker(\overline R_r-I_k)\bigr)
=K_{r+1}\cap\ker\tau_r
=\ker\bigl(\tau_r|_{K_{r+1}}\bigr).
\]
Moreover, if a vector in \(K_r\) is the reduction of
a vector in \(K_{r+1}\), then it has a fixed lift, so its obstruction class
is zero.  Conversely, suppose that \(y\in K_r\) satisfies
\(\theta_r(y)=0\).  For any lift \(\widetilde y\), there is some
\(\overline{z(x)}\in k\) such that
\[
\delta(\widetilde y)
=\iota_r\bigl((\overline R_r-I_k)\overline{z(x)}\bigr).
\]
The corrected lift
\(\widetilde y-\iota_r(\overline{z(x)})\) has zero defect and
belongs to \(K_{r+1}\). Thus \(\tau_r(K_{r+1})=\ker\theta_r\).

The short exact sequence gives
\[
\dim K_{r+1}
=\dim\ker(\overline R_r-I_k)+\dim\ker\theta_r
=\dim K_r+\dim\ker(\overline R_r-I_k)
  -\operatorname{rank}\theta_r.
\]
\end{proof}

\begin{corollary}\label{res:n012-unobstructed}
The identity
\[
\dim\ker\bigl(R-I_{\mathcal R_{f,m}}\bigr)
=\sum_{r=0}^{m-1}\dim\ker(\overline R_r-I_k)
\]
holds if and only if \(\theta_r=0\) for every \(0\le r<m\).
In particular, this equality holds if each reduction map
\(\tau_r:\mathcal R_{f,r+1}\to\mathcal R_{f,r}\) admits an
\(\mathbb F_q\)-linear section \(s_r\) satisfying
\[
\tau_r s_r=I_{\mathcal R_{f,r}},\qquad R_{r+1}s_r=s_rR_r.
\]

\end{corollary}
\begin{proof}
Since \(K_0=0\) and
\(K_m=\ker(R-I_{\mathcal R_{f,m}})\), iterating~\eqref{eq:obstruction-recursion} yields
\[
\dim\ker(R-I_{\mathcal R_{f,m}})
=\sum_{r=0}^{m-1}\dim\ker(\overline R_r-I_k)
 -\sum_{r=0}^{m-1}\operatorname{rank}\theta_r.
\]
Since \(\operatorname{rank}\theta_r\ge0\), the additive formula
holds if and only if every \(\theta_r\) vanishes. Now suppose that the
stated sections exist. For every \(y\in K_r\),
\[
R_{r+1}s_r(y)=s_rR_r(y)=s_r(y)
\quad\Longrightarrow\quad\theta_r(y)=0.\qedhere
\]
\end{proof}

\begin{example}
Let \(q=2\), \(f=x-1\), \(m=2\) and \(y=x-1\).  Then
\[
\mathcal R_{f,2}=\mathbb F_2[x]/((x-1)^2)
\cong\mathbb F_2[y]/(y^2),
\qquad R(v)=xv=(1+y)v.
\]
This is the local return map with \(D=1\) and the unit \(W=x\), so it
satisfies the hypotheses of \cref{res:local-layer-representation}.
Both induced layer maps are the identity, whereas
\[
(R-I_{\mathcal R_{f,2}})v=yv
\]
has the one-dimensional kernel \(y\mathcal R_{f,2}\).
The sum of the two layer dimensions is \(2\). The difference is
accounted for by \(\theta_1\), which sends the fixed class of \(1\)
modulo \(y\) to the nonzero class of \(1\) in the cokernel.
\end{example}

\vspace{0pt}
\subsection{CRT coordinates and the canonical lift}
\label{sec:crt-ideal}
We now give a second description of the primary components. It
separates the \(P\)-part of the length from the residue fields and
will also be used in Section~\ref{sec:full-return}.
We extend the notation \(k_j,\alpha_j,\delta_j\) in~\eqref{eq:kj}
to all \(1\le j\le t\).
By~\eqref{eq:crt-integers}, choose \(a_P,a_n\in\mathbb Z_N\) with
\[
a_P\equiv1\pmod P,\quad a_P\equiv0\pmod n,\qquad
a_n\equiv0\pmod P,\quad a_n\equiv1\pmod n.
\]
Set \(z=x^{a_P}\) and \(z_n=x^{a_n}\) in \(R_N\).
Then \(x=zz_n\), and \(z,z_n\) have orders \(P,n\), respectively.
The map \((i,h)\mapsto ia_P+ha_n\) is a bijection from
\(\mathbb Z_P\times\mathbb Z_n\) to \(\mathbb Z_N\), so the monomials
\(z^iz_n^h\) simply permute the original coordinate basis.
Applying the CRT to \(z_n^n-1=\prod_j f_j(z_n)\) gives
\begin{equation}\label{eq:v2}
R_N\cong\mathbb F_q[z,z_n]/\langle z^P-1,z_n^n-1\rangle
\cong\prod_{j=1}^t k_j[z]/\langle z^P-1\rangle.
\end{equation}
On component \(j\), the element \(z_n\) maps to \(\alpha_j\).
Put \(y=z-1\), so \(z^P-1=y^P\). For any field \(E\) of
characteristic \(p\) and \(0\leq i\leq P\), put
\[
\mathcal I_i(E)=\langle(z-1)^i\rangle
\subseteq E[z]/\langle z^P-1\rangle.
\]
For \(i\ne j\), the polynomial \(f_i(\alpha_j z)\) is a unit in
\(k_j[y]/\langle y^P\rangle\), whereas
\[
f_j(\alpha_j z)\equiv\alpha_j f_j'(\alpha_j)y\pmod{y^2}.
\]
Since \(\alpha_j\ne0\) and \(f_j\) is separable, the coefficient of
\(y\) is nonzero. Hence \(g(\alpha_j z)=y^{e_j}u_j(y)\) for a unit
\(u_j(y)\), and the code has image \(\prod_{j\in J}\mathcal I_{e_j}(k_j)\)
after omitting zero components. For \(j\in J\) the map
\begin{equation}\label{eq:ideal-coordinates}
\Psi_j:\mathcal A_j\longrightarrow\mathcal I_{e_j}(k_j),\qquad
[v]\longmapsto g(\alpha_j z)v(\alpha_j z)
\end{equation}
is an \(\mathbb F_q\)-linear isomorphism. Indeed, its kernel before
passing to the quotient is \(\langle f_j^{m_j}\rangle\), since
\(m_j=P-e_j\) and substitution sends \(f_j\) to \(y\) times a unit.
Both spaces have dimension \(m_j\delta_j\). In particular,
\(\Psi_j(f_j^r\mathcal A_j)=\mathcal I_{e_j+r}(k_j)\)
for \(0\leq r\leq m_j\).

By~\eqref{eq:b}, \(\mu_b\) fixes \(z\) and sends \(z_n\) to \(z_n^q\).
We first compute the fixed dimensions of
\[
\mathsf T_{b^u,A,\lambda}=\lambda\rho^A\mu_b^u,\qquad
0\leq u<o_b,\quad 0\leq A<N,\quad\lambda\in\mathbb F_q^*,
\]
where \(o_b=\operatorname{ord}_N(b)\). For \(j\in J\), set
\[
c_{j,u}=\gcd(\delta_j,u),\quad
\ell_{j,u}=\delta_j/c_{j,u}.
\]
Here \(\ell_{j,u}\) is the order of the Frobenius automorphism
\(a\mapsto a^{q^u}\) of \(\mathbb F_{q^{\delta_j}}\).
In particular, \(c_{j,0}=\delta_j\) and \(\ell_{j,0}=1\).

For positive integers \(c\) and \(\delta\) with \(c\mid\delta\),
recall from~\cite[Ch.~2]{lidl-niederreiter-finite-fields} that the
relative norm from \(\mathbb F_{q^\delta}\) to \(\mathbb F_{q^c}\) is given by
\begin{equation}\label{eq:relative-norm}
N_{\mathbb F_{q^\delta}/\mathbb F_{q^c}}(z)
=z^{(q^\delta-1)/(q^c-1)},\qquad z\in\mathbb F_{q^\delta}.
\end{equation}
Since \(c_{j,u}\mid\delta_j\), we may set
\[
\mathcal N_{j,u}(A,\lambda)
:=N_{\mathbb F_{q^{\delta_j}}/\mathbb F_{q^{c_{j,u}}}}
(\lambda\alpha_j^A).
\]
We also define the lift depth parameter
\[
\kappa_{j,u}(A)=
\begin{cases}
P,&A=0,\\
\min\{P,p^{v_p(A)+v_p(\ell_{j,u})}\},&A>0.
\end{cases}
\]

\begin{theorem}\label{res:lifted-closed-fixed}
The fixed-subcode dimension of \(\mathsf T_{b^u,A,\lambda}\) is
\[
D_{b^u,A,\lambda}
=\sum_{j\in J}D_{j;b^u,A,\lambda}.
\]
Here
\[
D_{j;b^u,A,\lambda}=
\begin{cases}
c_{j,u}\min\{m_j,\kappa_{j,u}(A)\},&\mathcal N_{j,u}(A,\lambda)=1,\\
0,&\mathcal N_{j,u}(A,\lambda)\ne1.
\end{cases}
\]
In particular, the formula remains valid when
\(p\mid\ell_{j,u}\). Substituting these dimensions into~\eqref{eq:BG1-orbit-formula}
gives \(B_{G_1}(\mathcal C)\).
\end{theorem}
\begin{proof}
In the coordinates of~\eqref{eq:v2}, \(\mu_b^u\) acts on
\(k_j\) by \(\sigma(a)=a^{q^u}\) and fixes \(y\). The shift \(x^A\)
acts by multiplication by \(\alpha_j^A(1+y)^A\). Identify
\(k_j[y]/\langle y^{m_j}\rangle\) with \(\mathcal I_{e_j}(k_j)\)
via \(v(y)\mapsto y^{e_j}v(y)\). The induced operator on the
parameter ring is therefore
\[
\widehat L_j(v(y))=\beta_j(1+y)^A\sigma(v(y)),\qquad
\beta_j=\lambda\alpha_j^A,\quad \sigma(y)=y.
\]
For the least positive representative \(d_u\) of \(b^u\bmod N\),
the coordinate change from~\eqref{eq:com-formu} is obtained by
factoring \(y^{e_j}\) out of~\eqref{eq:ideal-coordinates}. Thus
\begin{equation}\label{eq:local-conjugacy}
U_j:\mathcal A_j\longrightarrow k_j[y]/\langle y^{m_j}\rangle,\qquad
U_j([v])=u_j(y)v((1+y)\alpha_j)\bmod y^{m_j},
\qquad \widehat L_j U_j=U_j L_j.
\end{equation}
The map \(U_j\) identifies the \(f_j\)-adic and \(y\)-adic filtrations,
so the fixed spaces also agree at each truncation level.

For the remainder of the local computation, fix \(j\) and set
\(c=c_{j,u}\), \(\ell=\ell_{j,u}\), \(m=m_j\),
\(\nu=\mathcal N_{j,u}(A,\lambda)\) and \(r_A(y)=(1+y)^A\). The fixed field of \(\sigma\) is
\(k_0=\mathbb F_{q^c}\), and \(\sigma\) has order \(\ell\).  Iterating
the local operator and using \(\sigma(r_A(y))=r_A(y)\) gives
\[
{\widehat L_j}^\ell(v(y))
=\left(\prod_{s=0}^{\ell-1}\sigma^s(\beta_j)\right)
  r_A(y)^\ell\sigma^\ell(v(y))
=\nu r_A(y)^\ell v(y).
\]
If \(v(y)\) is fixed by \({\widehat L_j}\), it is also fixed by \({\widehat L_j}^\ell\).
When \(\nu\ne1\), the polynomial
\(\nu r_A(y)^\ell-1\) has nonzero constant term \(\nu-1\) and is
a unit in \(k_j[y]/\langle y^m\rangle\).  We then have
\[
(\nu r_A(y)^\ell-1)v(y)=0\implies v(y)=0.
\]

Suppose that \(\nu=1\). By the finite-field form of Hilbert's
Theorem~90, \(\beta_j=\gamma/\sigma(\gamma)\) for some \(\gamma\in k_j^*\).
Indeed, the homomorphism \(\gamma\mapsto\gamma/\sigma(\gamma)\) on
\(k_j^*\) has kernel \(k_0^*\), and its image lies in the kernel of
the relative norm. Since the norm is surjective, its kernel and this
image both have order \((|k_j|-1)/(|k_0|-1)\) and hence coincide.
Substituting \(v(y)=\gamma w(y)\) conjugates \(\widehat L_j\) to
\(w(y)\mapsto r_A(y)\sigma(w(y))\). By the normal basis theorem,
we may choose a basis \(\eta,\sigma(\eta),\ldots,\sigma^{\ell-1}(\eta)\)
of \(k_j\) over \(k_0\)~\cite[Ch.~2]{lidl-niederreiter-finite-fields}.
Expand \(w(y)\) in the chosen normal basis as
\[
w(y)=\sum_{i=0}^{\ell-1}\sigma^i(\eta)w_i(y),\qquad
w_i(y)\in k_0[y]/\langle y^m\rangle.
\]
The equation \(w(y)=r_A(y)\sigma(w(y))\) is equivalent to
$w_i(y)=r_A(y)w_{i-1}(y)$ for
 $i\in\mathbb Z_{\ell}$.
Then all coefficients are uniquely determined by \(w_0(y)\), and the
cycle closes precisely when
\[
\bigl((1+y)^{A\ell}-1\bigr)w_0(y)=0\pmod{y^m}.
\]
If \(A=0\), the polynomial in parentheses vanishes, so every \(w_0(y)\)
is admissible. Suppose now that \(A>0\). Put \(A\ell=p^\tau M\),
where \(\tau=v_p(A\ell)\) and \(p\nmid M\). Then
$
(1+y)^{A\ell}-1
=\bigl((1+y)^M-1\bigr)^{p^\tau}.
$
The coefficient of \(y\) in \((1+y)^M-1\) is nonzero. Hence
\[
v_y\bigl((1+y)^{A\ell}-1\bigr)=p^\tau
=p^{v_p(A)+v_p(\ell)},
\]
where \(v_y\) denotes the \(y\)-adic valuation.
Multiplication by \(y^t\) times a unit in \(k_0[y]/\langle y^m\rangle\)
has kernel \(\langle y^{\max\{m-t,0\}}\rangle\), of dimension
\(\min\{m,t\}\) over \(k_0\). Combining the two cases, the space of
admissible \(w_0(y)\) has \(k_0\)-dimension \(\min\{m,\kappa_{j,u}(A)\}\).
Since
\([k_0:\mathbb F_q]=c\), the corresponding \(\mathbb F_q\)-dimension is
\[
c\cdot\min\{m,\kappa_{j,u}(A)\}.
\]
This calculation does not require \(p\nmid\ell\).

Each primary component is invariant under \(\mathsf T_{b^u,A,\lambda}\).
Summing the local dimensions over \(j\in J\) gives the claimed
fixed-subcode dimension by \cref{res:n012-universal-specialization}.
\end{proof}
Retain the notation \(\widehat L_j,\beta_j,\sigma\) from the proof of
\cref{res:lifted-closed-fixed}. For \(j\in J\) and \(0\le r\le m_j\), set
\[
\mathcal S_{j,r}=k_j[y]/\langle y^r\rangle,\qquad
K_{j,r}=\ker\bigl(\widehat L_{j,r}-I_{\mathcal S_{j,r}}\bigr),
\]
where \(\widehat L_{j,r}\) is induced by \(\widehat L_j\). For \(0\le r<m_j\), let
\[
\iota_{j,r}:k_j\longrightarrow\mathcal S_{j,r+1},
\qquad a\longmapsto ay^r,
\]
and use \(\iota_{j,r}\) to identify \(k_j\) with the layer
\(y^r\mathcal S_{j,r+1}\). Under this identification, the induced map is
\(\overline{\widehat L}_{j,r}(a)=\beta_j\sigma(a)\).
\begin{corollary}
\label{res:lifted-obstruction-ranks}
For \(0\le r<m_j\), let \(\theta_{j,r}\) be the obstruction map
of~\eqref{eq:theta} in the above \(y\)-adic coordinates. Its value is independent of the choice of lift, and
\[
\operatorname{rank}_{\mathbb F_q}\theta_{j,r}=
\begin{cases}
c_{j,u},&\mathcal N_{j,u}(A,\lambda)=1\text{ and }r\ge\kappa_{j,u}(A),\\
0,&\text{otherwise}.
\end{cases}
\]
Moreover, if \(\mathcal N_{j,u}(A,\lambda)\ne1\), then no associated graded layer has a
nonzero fixed vector. Suppose that \(\mathcal N_{j,u}(A,\lambda)=1\).
For \(1\le r\le m_j\), a nonzero element of \(K_{j,1}\) lifts to
\(K_{j,r}\) if and only if \(r\le\kappa_{j,u}(A)\). The reductions
\(K_{j,r+1}\to K_{j,r}\) are surjective for all \(0\le r<m_j\)
if and only if \(m_j\le\kappa_{j,u}(A)\).
\end{corollary}
\begin{proof}
On the
associated graded layer
\(y^r\mathcal S_{j,r+1}/y^{r+1}\mathcal S_{j,r+1}\cong k_j\), the factor
\((1+y)^A\) reduces to \(1\).  Hence the induced map is
\[
\overline{\widehat L}_{j,r}(a)=\beta_j\sigma(a),
\qquad a\in k_j.
\]
The equation \(\overline{\widehat L}_{j,r}(a)=a\) has a nonzero solution
exactly when \(\mathcal N_{j,u}(A,\lambda)=1\).  In that case, its solution space is
one-dimensional over \(\mathbb F_{q^{c_{j,u}}}\).  Therefore,
\[
\dim_{\mathbb F_q}\ker(\overline{\widehat L}_{j,r}-I_{k_j})
=
\begin{cases}
c_{j,u},&\mathcal N_{j,u}(A,\lambda)=1,\\
0,&\mathcal N_{j,u}(A,\lambda)\ne1.
\end{cases}
\]

The local calculation in the proof of \cref{res:lifted-closed-fixed},
with \(m_j\) replaced by \(r\), gives
\[
\dim_{\mathbb F_q}K_{j,r}
=
\begin{cases}
c_{j,u}\min\{r,\kappa_{j,u}(A)\},
 &\mathcal N_{j,u}(A,\lambda)=1,\\
0,&\mathcal N_{j,u}(A,\lambda)\ne1.
\end{cases}
\]
Applying \cref{res:n012-T2} to the \(y\)-adic filtration in these
coordinates, we obtain from~\eqref{eq:obstruction-recursion}
\[
\operatorname{rank}_{\mathbb F_q}\theta_{j,r}
=\dim\ker(\overline{\widehat L}_{j,r}-I_{k_j})
 +\dim K_{j,r}-\dim K_{j,r+1}.
\]
For \(\mathcal N_{j,u}(A,\lambda)\ne1\), all three dimensions vanish.
Otherwise, put \(\kappa=\kappa_{j,u}(A)\). Then
\[
\operatorname{rank}\theta_{j,r}
=c_{j,u}\bigl(1+\min\{r,\kappa\}-\min\{r+1,\kappa\}\bigr)
=c_{j,u}\mathbf1_{r\ge\kappa}.
\]
By \cref{res:n012-T2}, the reduction \(K_{j,r+1}\to K_{j,r}\)
is surjective exactly when \(\theta_{j,r}=0\). Thus, in the norm-one
case, all these reductions are surjective if and only if \(m_j\le\kappa\).

To determine how far a nonzero fixed residue class lifts, let \(1\le r\le m_j\).
If \(r\le\kappa\), all preceding obstruction maps vanish, so
\(K_{j,r}\to K_{j,1}\) is surjective. If \(r>\kappa\), iterating
the fixed-point equation under the norm-one condition as in the
proof of
\cref{res:lifted-closed-fixed} gives
{\[
 \bigl((1+y)^{A\ell_{j,u}}-1\bigr)v(y)\equiv0\pmod{y^r}
 \qquad\text{for every }v(y)\in K_{j,r}.
\]}
Since \(\kappa<r\le m_j\le P\), the first factor has
\(y\)-adic valuation \(\kappa\). Hence \(v(y)\) is divisible by
\(y^{r-\kappa}\) and reduces to zero modulo \(y\).
\end{proof}

The following example exhibits a nonzero lifting obstruction when
\(p\mid\ell_{j,u}\).

\begin{example}\label{res:lifted-wild-example}
Let \(q=3\), \(P=9\), \(n=13\), and
\[
f(x)=x^3+x^2+2,\qquad
\mathcal{C}=\left\langle\frac{x^{117}-1}{f(x)^4}\right\rangle.
\]
The polynomial \(f(x)\) is an irreducible factor of \(x^{13}-1\), and
\(\dim \mathcal{C}=12\).  The lift is \(b=55\pmod{117}\), of order three.
Indeed, \(f(x)\) has no root in \(\mathbb F_3\) and divides \(x^{13}-1\),
while \(55\equiv3\pmod{13}\) and \(55\equiv1\pmod9\).
For \(u=1\), the active component has \(\delta=3\), \(c=1\), and
\(\ell=3\). Since every root \(\alpha\) of \(f(x)\) has order \(13\),
it follows from~\eqref{eq:relative-norm} that
\[
N_{\mathbb F_{27}/\mathbb F_3}(\alpha^A)
=(\alpha^A)^{(27-1)/(3-1)}=\alpha^{13A}=1.
\]
\Cref{res:lifted-closed-fixed} gives
\[
\dim\operatorname{Fix}_{\mathcal{C}}(\mu_{55})=4,\qquad
\dim\operatorname{Fix}_{\mathcal{C}}(\rho\mu_{55})=3.
\]
For the second operator, \(\kappa=3\), so the fixed dimensions on
successive truncations are \(1,2,3,3\).  By
\cref{res:lifted-obstruction-ranks}, exactly the final lifting obstruction
has rank one.  Both the Frobenius order \(\ell=3\) and the
order 9 of \(\rho\mu_{55}|_{\mathcal{C}}\) are divisible by the characteristic.
To verify that \(\rho\mu_{55}|_{\mathcal C}\) has order 9,
observe that
\[
(\rho\mu_{55})^3=\rho^{1+55+55^2}=\rho^{39}
\]
as a transformation of \(R_N\).  On the active component it multiplies
by \((1+y)^{39}\), whose difference from one has valuation three and
is nonzero modulo \(y^4\).  Thus the third power has order 3, and
\(\rho\mu_{55}|_{\mathcal{C}}\) has order 9.
\end{example}

\subsection{Special cases}
We first compare the two coordinate descriptions when \(m_j=1\),
and then consider codes with a single primary factor. Finally, we
study return maps whose order is coprime to \(p\).

{For \(0\le u<o_b\), let \(d_u\) be the least positive representative
of \(b^u\bmod N\). Suppose \(m_j=1\) and put
\[
c_j=c_{j,u},\qquad
a_j=\bigl[\lambda x^Aa_{d_u}(x)\bigr]_{f_j(x)}\in k_j^*.
\]}

\begin{corollary}\label{res:n012-T3}
The local operator induced by \(\mathsf T_{d_u,A,\lambda}\) is
\[
L_j:k_j\longrightarrow k_j,
\qquad z\longmapsto a_jz^{q^u},
\]
and
\[
\dim_{\mathbb F_q}\operatorname{Fix}_{k_j}(L_j)
=
\begin{cases}
c_j,
&
N_{k_j/\mathbb F_{q^{c_j}}}(a_j)=1,\\
0,&\text{otherwise}.
\end{cases}
\]
\end{corollary}
\begin{proof}
By \cref{lem:ax}, \(a_{d_u}(x)\) is coprime to \(h(x)\), so \(a_j\ne0\).
Since \(d_u\equiv q^u\pmod n\), the substitution in~\eqref{eq:com-formu}
acts on \(k_j\) by \(\sigma(z)=z^{q^u}\). Thus \(L_j(z)=a_j\sigma(z)\).
With \(\beta_j=\lambda\alpha_j^A\) and \(m_j=1\), the change of
coordinates in~\eqref{eq:local-conjugacy}
is multiplication by \(u_j(0)\). It follows that
\[
a_j=\beta_j\frac{\sigma(u_j(0))}{u_j(0)},\qquad
N_{k_j/\mathbb F_{q^{c_j}}}(a_j)=\mathcal N_{j,u}(A,\lambda).
\]
The assertion now follows from \cref{res:lifted-closed-fixed}.
Equivalently, if \(z_0\) is a nonzero fixed point, then the whole
fixed space is \(z_0\mathbb F_{q^{c_j}}\).
\end{proof}

Suppose \(P\ge3\). For the repeated-root family
\[
N=P=p^s,\qquad
\mathcal{C}=\langle(x-1)^{P-m}\rangle,\qquad
1\le m\le P-2,
\]
one has \(b=1\) and \(G_1=G_0\).

\begin{proposition}
\label{res:local-repeated-family}
For \(0\le A<P\) and \(\lambda\in\mathbb F_q^*\), the operator
\(\mathsf T_{1,A,\lambda}=\lambda\rho^A\) has fixed-subcode dimension
\[
\dim_{\mathbb F_q}
\operatorname{Fix}_{\mathcal{C}}(\mathsf T_{1,A,\lambda})=
\begin{cases}
0,&\lambda\ne1,\\
m,&\lambda=1,\ A=0,\\
\min\{m,p^{v_p(A)}\},&\lambda=1,\ 1\le A<P.
\end{cases}
\]
Consequently,
\[
B_{G_1}(\mathcal{C})=B_{G_0}(\mathcal{C})=
\frac{
q^m-1+
\displaystyle\sum_{v=0}^{s-1}
(p-1)p^{s-v-1}
\bigl(q^{\min(m,p^v)}-1\bigr)
}{
P(q-1)
}.
\]
In particular, taking \(m=P-2\) shows that the formula applies to the
repeated-root codes
\(\mathcal C=\langle(x-1)^2\rangle\) for arbitrarily large
lengths \(P=p^s\).
\end{proposition}
\begin{proof}
Here \(n=1\) and \(b=1\), so \(G_1=G_0\) and only \(u=0\)
occurs in~\eqref{eq:BG1-orbit-formula}. The only primary component has
\(f_1(x)=x-1\), \(m_1=m\), and \(\alpha_1=1\). Thus
\(c_{1,0}=\ell_{1,0}=1\) and \(\mathcal N_{1,0}(A,\lambda)=\lambda\).
Since \(\kappa_{1,0}(0)=P\) and \(\kappa_{1,0}(A)=p^{v_p(A)}\)
for \(1\le A<P\), the dimension formula follows from
\cref{res:lifted-closed-fixed}.
In the orbit average, the identity contributes \(q^m-1\) and all
terms with \(\lambda\ne1\) vanish.
For each \(0\le v<s\), the number of
integers \(A\in\{1,\ldots,P-1\}\) satisfying \(v_p(A)=v\) is
\[
p^{s-v}-p^{s-v-1}=(p-1)p^{s-v-1},
\]
and each corresponding operator with \(\lambda=1\) has
\(q^{\min\{m,p^v\}}-1\) nonzero fixed codewords.  Substituting these
counts into~\eqref{eq:BG1-orbit-formula} with \(o_b=1\) and \(N=P\)
gives the stated orbit bound.
\end{proof}

We return to the general local operator of
\cref{res:local-layer-representation}. Suppose that
\(R(v(x))=W(x)v(x^D)\bmod f(x)^m\) has order \(t_R\) with
\(\gcd(t_R,p)=1\). Put \(\delta=\deg f\) and let
\(\sigma(z)=z^{q^v}\) be the automorphism of
\(k\cong\mathbb F_{q^\delta}\) induced by substitution by \(x^D\). Let
\[
c=\gcd(\delta,v),\qquad h_0=\delta/c,\qquad
\omega=N_{\mathbb F_{q^\delta}/\mathbb F_{q^c}}(\overline W),
\]
where \(\overline W\) is the image of \(W(x)\) in \(k^*\), and let
\(\overline D\in\mathbb F_p^*\) be the residue class of \(D\).

\begin{corollary}\label{res:local-coprime-order}
All obstruction maps \(\theta_r\) vanish, and
\[
\dim_{\mathbb F_q}\operatorname{Fix}_{\mathcal R_{f,m}}(R)
=c\bigl|\{\,0\le r<m:
\omega\overline D^{\,rh_0}=1\,\}\bigr|.
\]
If \(D\equiv1\pmod p\), this dimension is \(mc\) when \(\omega=1\),
and zero otherwise.
\end{corollary}
\begin{proof}
Fix \(0\le r<m\), and choose an \(\mathbb F_q\)-linear section
\(s_r:\mathcal R_{f,r}\to\mathcal R_{f,r+1}\) of the reduction map
\(\tau_r\). Since \(\gcd(t_R,p)=1\), the scalar \(t_R^{-1}\) exists in
\(\mathbb F_q\).  Define
\[
s_{r,\mathrm{av}}
={t_R^{-1}\sum_{i=0}^{t_R-1}}R_{r+1}^{-i}s_rR_r^i.
\]
Using \(\tau_rR_{r+1}=R_r\tau_r\) and
\(\tau_rs_r=I_{\mathcal R_{f,r}}\), one obtains
\[
\tau_rs_{r,\mathrm{av}}
={t_R^{-1}\sum_{i=0}^{t_R-1}}R_r^{-i}(\tau_rs_r)R_r^i
=I_{\mathcal R_{f,r}}.
\]
Moreover, reindexing the sum and using
\(R_{r+1}^{t_R}=I_{\mathcal R_{f,r+1}}\) and
\(R_r^{t_R}=I_{\mathcal R_{f,r}}\) give
\[
R_{r+1}s_{r,\mathrm{av}}=s_{r,\mathrm{av}}R_r.
\]
Thus every reduction map has an \(R\)-equivariant section.  By
\cref{res:n012-unobstructed}, all obstruction maps vanish and hence
\[
\dim_{\mathbb F_q}\operatorname{Fix}_{\mathcal R_{f,m}}(R)
=\sum_{r=0}^{m-1}
\dim_{\mathbb F_q}\ker(\overline R_r-I_k).
\]

It remains to determine \(\dim_{\mathbb F_q}\ker(\overline R_r-I_k)\)
for each \(0\le r<m\). Let
\[
\alpha:=x+\langle f(x)\rangle\in k=\mathbb F_q[x]/\langle f(x)\rangle.
\]
Then \(f(\alpha)=0\). Since \(f(x)\mid x^n-1\) and \(\gcd(n,p)=1\),
\(f(x)\) is square-free, so \(f'(\alpha)\ne0\).
Moreover, \(\alpha^n=1\), so \(\alpha\ne0\). Differentiating
\(f(x^D)=f(x)\eta(x)\) and evaluating at \(x=\alpha\) yields
\[
\overline\eta
=\overline D\,\alpha^{D-1}
  \frac{f'(\alpha^D)}{f'(\alpha)}
=\overline D\,
  \frac{\sigma(\alpha f'(\alpha))}{\alpha f'(\alpha)}.
\]
The norm of the quotient
\(\sigma(\alpha f'(\alpha))/(\alpha f'(\alpha))\) to the fixed field
\(\mathbb F_{q^c}\) is one.  Since the order of \(\sigma\) is \(h_0\),
the layer multiplier in \cref{res:local-layer-representation} satisfies
\[
N_{\mathbb F_{q^\delta}/\mathbb F_{q^c}}
  (\overline W\,\overline\eta^{\,r})
=\omega\,\overline D^{\,rh_0}.
\]
The finite-field norm criterion in the proof of \cref{res:lifted-closed-fixed} shows that
\(\ker(\overline R_r-I_k)\) has \(\mathbb F_q\)-dimension \(c\) when
\(\omega\overline D^{rh_0}=1\), and dimension zero otherwise.  Summing
over \(0\le r<m\) gives the fixed-space dimension.  If \(D\equiv1\pmod p\),
then \(\overline D=1\).  Hence all \(m\) layers contribute
dimension \(c\) when \(\omega=1\), and none contributes otherwise.  Thus the total
dimension is \(mc\) or zero, respectively.
\end{proof}

\vspace{0pt}
\section{Fixed Spaces for the Full Multiplier Stabilizer}
\label{sec:full-return}

For the canonical lift, each primary component is invariant and
the multiplier fixes \(z\). A general \(d\in A_{\mathcal C}\) may
permute the components and act nontrivially on \(z\). We first
follow a cycle of primary components and then use the cycles of
an affine permutation on \(\mathbb Z_P\) to compute its contribution
to \(D_{d,A,\lambda}\) in the orbit average of \cref{res:n005-T2}.

\subsection{The return equation over a fixed field}

Fix \(\mathsf T_{d,A,\lambda}\) and a cycle \(\mathcal O\) of
\(\pi_d|_J\). Choose \(j\in\mathcal O\) and put
\[
a=|\mathcal O|,\qquad D=d^a,\qquad S=A\sum_{i=0}^{a-1}d^i.
\]
By~\eqref{eq:multiplication},
\(\mathsf T_{d,A,\lambda}^{\,a}=\mathsf T_{D,S,\lambda^a}\),
where the first two subscripts are reduced modulo \(N\).
Put \(k=k_j\), \(\alpha=\alpha_j\), \(e=e_j\) and \(m=P-e\).
Since \(\pi_D(j)=j\), the element \(\alpha^D\) is a conjugate of
\(\alpha\) over \(\mathbb F_q\). Let \(\sigma\) be the automorphism of
\(k\) over \(\mathbb F_q\) sending \(\alpha\) to \(\alpha^D\). Set
\[
k_0=k^{\langle\sigma\rangle},\quad c=[k_0:\mathbb F_q],\quad
\ell=[k:k_0],\quad \beta=\lambda^a\alpha^S,\quad
\nu=N_{k/k_0}(\beta).
\]
In particular, \(\ell\) is the order of \(\sigma\), whereas \(a\)
is the length of the primary cycle.

On \(\mathbb Z_P\), define \(\tau(i)=Di+S\pmod P\), and let
\(M_\tau\) be the linear map \(z^i\mapsto z^{\tau(i)}\) on
\(E[z]/\langle z^P-1\rangle\) for any extension \(E\) of \(k_0\).
Since \(p\nmid D\), the polynomial \(z^D-1\) has a simple zero at
\(1\). Thus \(M_\tau:v(z)\mapsto z^S v(z^D)\) preserves
\(\mathcal I_e(E)\).

To express the return map \(R_j\) of \cref{res:n012-T1} in
the coordinates of~\eqref{eq:ideal-coordinates}, take \(1\le d<N\)
and \(0\le A<N\). With \(D\) and \(S\) taken as integers before
reduction modulo \(N\), the product defining \(W(x)\) gives the
following identity in \(\mathbb F_q[x]\).
{\[
\begin{aligned}
 g(x)W(x)
 &=\lambda^a x^S g(x)\prod_{i=0}^{a-1}a_d(x^{d^i})=\lambda^a x^S g(x^D).
\end{aligned}
\]}
The product telescopes because \(g(x)a_d(x)=g(x^d)\)
by \cref{lem:ax}. For \([u]\in\mathcal A_j\), choose a representative
\(u\in\mathbb F_q[x]\). Evaluating at \(x=\alpha z\) and using
\(\sigma(\alpha)=\alpha^D\), we obtain
{\[
\begin{aligned}
 \Psi_j\bigl(R_j([u])\bigr)
 &=g(\alpha z)W(\alpha z)u((\alpha z)^D)=\lambda^a(\alpha z)^S g((\alpha z)^D)u((\alpha z)^D)=\beta M_\tau\sigma\bigl(\Psi_j([u])\bigr).
\end{aligned}
\]}
Thus the return map on the code ideal is given by
\begin{equation}\label{eq:return-ideal}
\widehat R_j=\Psi_j R_j\Psi_j^{-1},\qquad
\widehat R_j(v)=\beta M_\tau\sigma(v),\qquad v\in\mathcal I_e(k),
\end{equation}
where \(\sigma\) acts on the coefficients.

\begin{lemma}\label{lem:split-return}
The contribution of \(\mathcal O\) to \(D_{d,A,\lambda}\) is
\[
\dim_{\mathbb F_q}\ker(R_j-I_{\mathcal A_j})
=c\,\dim_{k_0}\{v\in\mathcal I_e(k_0):\nu M_\tau^\ell v=v\}.
\]
\end{lemma}
\begin{proof}
The map \(\widehat R_j\) is \(k_0\)-linear. Extending scalars to
an algebraic closure \(\Omega\) of \(k_0\) preserves the nullity
of \(\widehat R_j-I_{\mathcal I_e(k)}\). Since \(k/k_0\) is a
separable extension with Galois group generated by \(\sigma\), the
CRT applied to the minimal polynomial of a primitive element gives
\[
k\otimes_{k_0}\Omega\ \cong\ \Omega^\ell,\qquad
u\otimes w\longmapsto\bigl(\sigma^i(u)w\bigr)_{0\leq i<\ell}.
\]
The ideal splits into \(\ell\) copies of \(\mathcal I_e(\Omega)\).
As \(M_\tau\) is defined over the prime field, the fixed-point
equations in~\eqref{eq:return-ideal} become
\[
v_i=\sigma^i(\beta)M_\tau v_{i+1},\qquad i\in\mathbb Z_\ell.
\]
All coordinates are determined by \(v_0\), and consistency around
the cycle is equivalent to \(v_0=\nu M_\tau^\ell v_0\). This last
equation is defined over \(k_0\), so its nullity over \(\Omega\)
equals its nullity over \(k_0\). Multiplication by
\([k_0:\mathbb F_q]=c\) gives the stated dimension.
\end{proof}

\subsection{Affine cycles and multiplicity constraints}

Write each cycle of \(\tau^\ell\) as \(Q=(i_0,\ldots,i_{L-1})\),
where \(i_{r+1}=\tau^\ell(i_r)\) with indices modulo \(L\), and use
representatives \(0\leq i_r<P\). Let
\(\mathcal L_\nu=\{Q:\nu^{|Q|}=1\}\) and
\(h_{\mathcal O}=|\mathcal L_\nu|\).
For \(Q\in\mathcal L_\nu\), define the column of the
\(e\times h_{\mathcal O}\) matrix \(H_{\mathcal O}\) over \(k_0\) by
\begin{equation}\label{eq:cycle-matrix}
H_{\mathcal O}(u,Q)=\sum_{r=0}^{L-1}\nu^r\binom{i_r}{u},
\qquad 0\leq u<e.
\end{equation}
The binomial coefficients are reduced modulo \(p\).
A matrix with no rows or no columns has rank zero.

\begin{theorem}\label{thm:affine-return}
For \(d\in A_{\mathcal C}\), \(A\in\mathbb Z_N\), and
\(\lambda\in\mathbb F_q^*\), the fixed-subcode dimension is
\begin{equation}\label{eq:full-nullity}
D_{d,A,\lambda}=\sum_{\mathcal O}
c_{\mathcal O}\bigl(h_{\mathcal O}
-\operatorname{rank}_{k_{0,\mathcal O}}H_{\mathcal O}\bigr),
\end{equation}
where \(\mathcal O\) ranges over the cycles of \(\pi_d|_J\) and
\(k_{0,\mathcal O},c_{\mathcal O}\) denote the corresponding \(k_0,c\).
Each matrix has at most \(P-1\) rows and at most \(P\) columns.
The formula holds even if \(p\) divides the order of \(\sigma\)
or of \(\tau\).
\end{theorem}
\begin{proof}
On a cycle \(Q\), the equation \(\nu M_\tau^\ell v=v\) forces
the coefficient at \(i_{r+1}\) to equal \(\nu\) times that at \(i_r\).
If \(\nu^L\ne1\), all coefficients on \(Q\) vanish. Otherwise the
solutions supported on \(Q\) are the multiples of
\[
v_Q(z)=\sum_{r=0}^{L-1}\nu^r z^{i_r}.
\]
These vectors have disjoint supports and form a basis of the
solution space in \(k_0[z]/\langle z^P-1\rangle\). Changing the
starting point of \(Q\) only rescales \(v_Q\).

For \(v(z)=\sum_{Q\in\mathcal L_\nu}\gamma_Qv_Q(z)\), let
\(\boldsymbol{\gamma}=(\gamma_Q)_{Q\in\mathcal L_\nu}\) be the
column vector of coefficients over \(k_0\).
Expanding \(z^{i_r}=(1+(z-1))^{i_r}\) shows that the coefficient
of \((z-1)^u\) in \(v_Q(z)\) is \(H_{\mathcal O}(u,Q)\)
from~\eqref{eq:cycle-matrix}. By the Hasse derivative
criterion~\cite{on_repeated-root_cyclic_codes}, \(v(z)\) belongs to
\(\mathcal I_e(k_0)\) if and only if its first \(e\) coefficients
in powers of \(z-1\) vanish. Thus
\[
v(z)\in\mathcal I_e(k_0)
\iff \sum_{Q\in\mathcal L_\nu}H_{\mathcal O}(u,Q)\gamma_Q=0
\quad(0\leq u<e)
\iff H_{\mathcal O}\boldsymbol{\gamma}=0.
\]
Since the \(v_Q\) are linearly independent, each vector in
\(\ker H_{\mathcal O}\) determines a unique solution in
\(\mathcal I_e(k_0)\), and conversely. By the rank--nullity theorem,
this solution space has dimension
\(h_{\mathcal O}-\operatorname{rank}_{k_0}H_{\mathcal O}\).
Multiplying by \(c\) as in \cref{lem:split-return} and summing over
the primary cycles gives~\eqref{eq:full-nullity}.

The matrix has \(e\leq P-1\) rows and at most \(P\) columns, since
each column corresponds to a distinct cycle of \(\tau^\ell\) on
\(\mathbb Z_P\). In \cref{lem:split-return}, successive substitution
gives the equation for \(v_0\) without division by \(\ell\).
Similarly, iterating the coefficient relation around a cycle of
length \(L\) gives the factor \(\nu^L\) without division by \(L\).
Hence the proof also applies when \(p\mid\ell\) or \(p\mid L\).
\end{proof}

Substitution of~\eqref{eq:full-nullity} into \cref{res:n005-T2}
gives \(B_{G_{\mathcal C}}(\mathcal C)\). The matrix dimensions in
\eqref{eq:cycle-matrix} depend on \(P\) and the local data, with
no factor of \(\deg f_j(x)\) in either dimension. If \(K\) is small
compared with \(P\), the global matrix in~\eqref{eq:global-fixed-dim}
may be smaller.

For \(d=b^u\), every primary cycle is a singleton and \(D\equiv1\pmod P\).
Thus \(M_\tau^\ell\) is multiplication by \(z^{A\ell}\).
If \(\nu\ne1\), then \(\nu z^{A\ell}-1\) is a unit and the contribution
is zero. If \(\nu=1\), the calculation in the proof of
\cref{res:lifted-closed-fixed} gives the order of vanishing of
\(z^{A\ell}-1\) at \(1\), truncated at \(P\), as \(\gcd(P,A\ell)\), with
\(\gcd(P,0)=P\). On \(\mathcal I_e(k_0)\) the kernel then has
dimension \(\min\{P-e,\gcd(P,A\ell)\}\) over \(k_0\). Since
\(P-e=m_j\) and \(\gcd(P,A\ell)=\kappa_{j,u}(A)\), this recovers
\cref{res:lifted-closed-fixed}.

\begin{remark}\label{rem:total-obstruction}
For a fixed cycle \(\mathcal O\), summing~\eqref{eq:obstruction-recursion}
from \(r=0\) to \(m-1\) and using \(K_0=0\) gives
\[
\sum_{r=0}^{m-1}\operatorname{rank}_{\mathbb F_q}\theta_r
=\sum_{r=0}^{m-1}\dim_{\mathbb F_q}\ker(\overline R_r-I_k)
-c\bigl(h_{\mathcal O}-\operatorname{rank}_{k_0}H_{\mathcal O}\bigr).
\]
Indeed, \(\Psi_j\) identifies the \(r\)-th filtration term with
\(\mathcal I_{e+r}(k)\), and the subtracted term is \(\dim_{\mathbb F_q}K_m\).
This identity gives the sum of the obstruction ranks for a general
return map. For the canonical lift, \cref{res:lifted-obstruction-ranks}
determines each rank separately.
\end{remark}

\begin{example}\label{ex:moving-components}
Let \(q=2\), \(P=4\), \(n=7\), and
\[
f_1(x)=x^3+x+1,\qquad f_2=x^3+x^2+1,\qquad
g(x)=(x+1)^3f_1^2f_2^2.
\]
Since \(x^7-1=(x+1)f_1(x)f_2(x)\), the code \(\mathcal C=\langle g(x)\rangle\) has
length \(28\) and dimension \(13\). Multiplication by \(3\) modulo \(7\)
interchanges the cyclotomic cosets \(\{1,2,4\}\) and \(\{3,6,5\}\).
The two cubic factors have equal multiplicities, so \(3\in A_{\mathcal C}\).
For \(\mathsf T_{3,0,1}=\mu_3\), their cycle has length \(a=2\)
and return parameters \(D=9\), \(S=0\). As \(9\equiv2\pmod7\),
\(\sigma\) is squaring on \(\mathbb F_8\), so \(\ell=3\), \(c=1\)
and \(\nu=1\). Since \(9\equiv1\pmod4\), all four cycles of
\(\tau^\ell\) are singletons. Here \(e=2\), and~\eqref{eq:cycle-matrix}
gives
\[
H_{\mathcal O}=\begin{pmatrix}1&1&1&1\\0&1&0&1\end{pmatrix}.
\]
The two cubic components together contribute \(4-2=2\) dimensions.
The component for \(x+1\) contributes one more, since its ideal
is spanned by \(1+z+z^2+z^3\), which \(\mu_3\) fixes.
Thus \(D_{3,0,1}=3\).
\end{example}

\begin{remark}\label{rem:qc-relation}
The coordinates in~\eqref{eq:v2} also relate these bounds to those
for quasi-cyclic codes~\cite{li-2023-quasi-cyclic-weight-bound}.
Writing a codeword as \(\sum_{i=0}^{P-1}z^iv_i(z_n)\) gives
\(P\) blocks of length \(n\), each represented by an element of
\(S_n=\mathbb F_q[z_n]/\langle z_n^n-1\rangle\).
The simultaneous block shift generates \(\langle\rho^P\rangle\),
since \(x^P=z_n^P\) and \(\gcd(P,n)=1\). The componentwise
substitution \(z_n\mapsto z_n^q\) is \(\mu_b\). Thus the block shift
and scalars generate a subgroup of \(G_0\), and adjoining this
substitution gives a subgroup of \(G_1\). For a nonzero code the
minimum number of \(S_n\)-generators is \(\max_j m_j\). Indeed,
the projection of any generating set onto the \(j\)-th constituent
must span \(\mathcal I_{e_j}(k_j)\) over \(k_j\), so at least \(m_j\)
generators are required for each \(j\). Conversely, pad the constituent
bases with zeros to a common size of \(\max_j m_j\) and combine the
vectors in corresponding positions by the CRT. The resulting vectors
generate the code over \(S_n\).
Hence the one-generator case corresponds to \(\max_j m_j=1\).
\end{remark}

\vspace{0pt}
\section{Weight Spectra and Strict Improvements}
\label{sec:applications}

We first exhibit an infinite family for which a nonzero lifting
obstruction occurs and the lifted bound grows while the number of
weights stays fixed. We then compare the three orbit counts on two
small codes. A second binary family allows us to characterize both
strict improvement and equality with the number of nonzero weights.

\subsection{An infinite binary family with nonzero lifting obstructions}

Let \(h\) be a positive odd integer and set
\[
\delta=2h,\qquad n=2^\delta-1,\qquad N=4n.
\]
Choose a primitive element \(\alpha\in\mathbb F_{2^\delta}\), let
\(f(x)\in\mathbb F_2[x]\) be its minimal polynomial, and
factor \(x^n-1\) as
\[
x^n-1=f(x)F(x).
\]
Define the repeated-root cyclic code
\[
\mathcal{C}_\delta=\langle f(x)F(x)^4\rangle
\subseteq\mathbb F_2[x]/\langle x^N-1\rangle
\]
and take \(b\) as in~\eqref{eq:b} with \(q=2\) and \(P=4\).
There is only one active component, corresponding to \(f(x)\).
We therefore suppress its index in the notation for the obstruction maps.

\begin{corollary}
\label{res:lifted-wild-family}
The code \(\mathcal{C}_\delta\) has dimension \(3\delta\).  For the lifted
operator \(\mathsf T_{b,1,1}=\rho\mu_b\),
\[
{\dim_{\mathbb F_2}\operatorname{Fix}_{\mathcal{C}_\delta}}
\bigl(\mathsf T_{b,1,1}\bigr)=2.
\]
Moreover,
\[
\operatorname{rank}\theta_0=\operatorname{rank}\theta_1=0,
\qquad
\operatorname{rank}\theta_2=1.
\]
Consequently, nonzero lifting obstructions occur for infinitely many
code lengths. In each case, the Frobenius automorphism
\(\sigma:a\mapsto a^2\) of \(\mathbb F_{2^\delta}\) has even order
\(\ell=\delta=2h\).
\end{corollary}
\begin{proof}
Since the primitive element \(\alpha\) has multiplicative order
\(n=2^\delta-1\), its minimal polynomial \(f(x)\) divides
\(x^n-1\).  Moreover, \(\alpha\) does not lie in a proper subfield of
\(\mathbb F_{2^\delta}\), so \(\deg f(x)=\delta\).  Since
\[
x^N-1=(x^n-1)^4=f(x)^4F(x)^4,
\]
the check polynomial of \(\mathcal{C}_\delta\) is \(f(x)^3\).  Thus the
only active primary component has multiplicity \(m=3\), and
\[
\dim_{\mathbb F_2}\mathcal C_\delta
=\deg\bigl(f(x)^3\bigr)=3\deg f(x)=3\delta.
\]

By~\eqref{eq:b} and~\eqref{eq:crt-units}, we have
\[
\operatorname{ord}_N(b)
=\operatorname{lcm}\bigl(\operatorname{ord}_n(2),1\bigr)
=\operatorname{ord}_n(2)=\delta.
\]
Indeed, \(2^\delta\equiv1\pmod n\), whereas
\(0<2^r-1<n\) for \(0<r<\delta\).  For \(u=1\), the notation of
\cref{res:lifted-closed-fixed} gives
\[
c=1,\qquad \ell=\delta,\qquad v_2(\ell)=1.
\]
Here the last equality follows from \(\delta=2h\) with \(h\) odd.
Since the fixed field is \(\mathbb F_2\), the norm condition holds. Indeed, by~\eqref{eq:relative-norm},
\[
N_{\mathbb F_{2^\delta}/\mathbb F_2}(\alpha)
=\alpha^{2^\delta-1}=\alpha^n=1.
\]
For \(A=1\) and \(P=4\), the formula gives
\[
\kappa=\min\{4,2^{v_2(1)+v_2(\ell)}\}=2.
\]
The closed fixed-space formula now gives
\[
\dim\operatorname{Fix}_{\mathcal{C}_\delta}(\rho\mu_b)
=c\min\{m,\kappa\}=\min\{3,2\}=2.
\]
By \cref{res:lifted-obstruction-ranks},
\(\operatorname{rank}\theta_r=1\) when
\(r\ge\kappa=2\).  Since \(0\le r<m=3\), only \(r=2\) satisfies this
condition.  Hence the first two obstruction maps have rank zero and the
final one has rank one.  Here \(\theta_2\) is the obstruction to lifting
fixed points from
\(\mathbb F_{2^\delta}[y]/\langle y^2\rangle\) to
\(\mathbb F_{2^\delta}[y]/\langle y^3\rangle\).

Finally, as \(h\) ranges over the positive odd integers, the lengths
\(N=4(2^{2h}-1)\) are pairwise distinct.  Hence the nonzero obstruction
occurs for infinitely many code lengths.
\end{proof}

For each divisor \(c\mid\delta\), put
\[
M_c=\frac{2^\delta-1}{2^c-1}
\]
and
\[
S_c=
\begin{cases}
M_c\!\left[
2(2^c-1)+(2^{2c}-1)+(2^{3c}-1)
\right],
&\delta/c\ \text{odd},\\[1mm]
2M_c\!\left[
(2^{2c}-1)+(2^{3c}-1)
\right],
&\delta/c\ \text{even}.
\end{cases}
\]

\begin{proposition}
\label{res:lifted-wild-bound}
The lifted-multiplier orbit bound for \(\mathcal C_\delta\) is
\[
B_{G_1}(\mathcal{C}_\delta)
=
\frac{1}{4n\delta}
\sum_{c\mid\delta}\varphi(\delta/c)S_c.
\]
In particular, \(B_{G_1}(\mathcal{C}_\delta)=6\), \(187\) and \(26325\) for
\(\delta=2,6,10\), respectively.
\end{proposition}
\begin{proof}
Since \(\mathbb F_2^*=\{1\}\), there is no nontrivial scalar parameter in
the fixed-point sum in Burnside's lemma.  Fix \(0\le u<\delta\), and put
\[
c=\gcd(\delta,u),\qquad \ell=\delta/c.
\]
The fixed field of the automorphism \(a\mapsto a^{2^u}\) of
\(\mathbb F_{2^\delta}\) is \(\mathbb F_{2^c}\).
By~\eqref{eq:relative-norm} and the fact that \(\alpha\) has order
\(n=2^\delta-1=(2^c-1)M_c\), the norm condition in
\cref{res:lifted-closed-fixed} becomes
\[
N_{\mathbb F_{2^\delta}/\mathbb F_{2^c}}(\alpha^A)
=\alpha^{AM_c}=1
\quad\Longleftrightarrow\quad
(2^c-1)\mid A.
\]
Thus only the shifts
\[
A=(2^c-1)k,\qquad 0\le k<4M_c,
\]
can have nonzero fixed vectors.  Because
\(4n=4(2^c-1)M_c\), these values of \(k\) parametrize exactly the shifts
modulo \(4n\) satisfying the norm condition.  Their distribution is given below.
\[
\begin{array}{c|c}
\text{class of }k&\text{number of representatives}\\ \hline
k=0&1\\
v_2(k)=0&2M_c\\
v_2(k)=1&M_c\\
v_2(k)\ge2,\ k\ne0&M_c-1
\end{array}
\]

For brevity in this binary family, put
\(D(A,u):=D_{b^u,A,1}\) for the fixed-space dimension of
\(\mathsf T_{b^u,A,1}=\rho^A\mu_b^u\).
If \((2^c-1)\nmid A\), then \(D(A,u)=0\). For the shifts
\(A=(2^c-1)k\) listed above, the case \(k=0\) gives \(D(0,u)=3c\).
For \(k>0\), we have \(v_2(A)=v_2(k)\) since \(2^c-1\) is odd.
Hence \cref{res:lifted-closed-fixed} gives
\[
D(A,u)
=c\cdot\min\!\left\{3,
  \min\{4,2^{v_2(k)+v_2(\ell)}\}\right\}.
\]
If \(\ell\) is odd, the four classes in the table have fixed dimensions
\(3c,c,2c,3c\), respectively.  Hence their total number of nonzero fixed
vectors is
\[
\begin{aligned}
&(2^{3c}-1)
 +2M_c(2^c-1)+M_c(2^{2c}-1)
 +(M_c-1)(2^{3c}-1)\\
&\qquad
=M_c\bigl[2(2^c-1)+(2^{2c}-1)+(2^{3c}-1)\bigr]
=S_c.
\end{aligned}
\]

Suppose that \(\ell\) is even.  Since \(\delta=2h\) with \(h\)
odd, one has \(v_2(\delta)=1\), and therefore \(v_2(\ell)=1\).  The four
classes now have fixed dimensions \(3c,2c,3c,3c\), respectively.  Their
total contribution is
\[
\begin{aligned}
&(2^{3c}-1)
 +2M_c(2^{2c}-1)+M_c(2^{3c}-1)
 +(M_c-1)(2^{3c}-1)\\
&\qquad
=2M_c\bigl[(2^{2c}-1)+(2^{3c}-1)\bigr]
=S_c.
\end{aligned}
\]

Finally, the number of integers \(u\) with \(0\le u<\delta\) and
\(\gcd(\delta,u)=c\) is \(\varphi(\delta/c)\).  Since
\(\operatorname{ord}_N(b)=\delta\), Burnside's lemma gives
\[
B_{G_1}(\mathcal C_\delta)=\frac{1}{4n\delta}
  \sum_{u=0}^{\delta-1}\sum_{A=0}^{4n-1}
  \bigl(2^{D(A,u)}-1\bigr)=\frac{1}{4n\delta}
  \sum_{c\mid\delta}\varphi(\delta/c)S_c.
\]
Evaluating
\(\frac{1}{4n\delta}\sum_{c\mid\delta}\varphi(\delta/c)S_c\) for
\(\delta=2,6,10\) yields the values
\(6\), \(187\) and \(26325\), respectively.
\end{proof}

To assess the sharpness of the bound in \cref{res:lifted-wild-bound},
we determine the weight distribution of \(\mathcal C_\delta\).
For a code \(\mathcal C\), write
\(W_{\mathcal C}(X)=\sum_{c\in\mathcal C}X^{\operatorname{wt}_H(c)}\)
for its weight enumerator.

\begin{proposition}\label{res:lifted-wild-weights}
Put \(Q=2^\delta\). The weight enumerator of \(\mathcal C_\delta\) is
\[
\begin{aligned}
W_{\mathcal C_\delta}(X)
={}&1+6(Q-1)X^Q+4(Q-1)(Q-2)X^{3Q/2}+(Q-1)(Q^2-3Q+3)X^{2Q}.
\end{aligned}
\]
In particular, \(\operatorname{WS}(\mathcal C_\delta)=\{Q,3Q/2,2Q\}\)
and \(s(\mathcal C_\delta)=3\).
\end{proposition}
\begin{proof}
Consider the binary cyclic code
\(\mathcal D=\langle F(x)\rangle\subseteq\mathbb F_2[x]/\langle x^n-1\rangle\).
Since \(\deg F(x)=n-\delta\), we have \(|\mathcal D|=Q\).
Evaluation at \(\alpha\) maps \(\mathcal D\) bijectively onto
\(\mathbb F_Q\). Indeed, any word in the kernel is divisible by both
\(F(x)\) and \(f(x)\), which are coprime since \(n\) is odd.
Such a word is therefore zero modulo \(x^n-1\).
Under this bijection a cyclic shift acts as multiplication by the
primitive element \(\alpha\). Hence the \(Q-1\) nonzero words form a
single orbit and have a common weight \(w\). By cyclicity, each
coordinate projection is a nonzero linear functional and takes the
value one on \(Q/2\) words. Counting the ones in all words gives
\((Q-1)w=nQ/2\), so \(w=Q/2\).

Group the coordinates of a word \(c(x)\) of length \(4n\) by their
indices modulo four and write
\[
c(x)=\sum_{i=0}^3 x^i u_i(x^4),\qquad \deg u_i(x)<n.
\]
Multiplication by \(F(x)^4=F(x^4)\) acts separately on the four
blocks, multiplying each \(u_i(x)\) by \(F(x)\) modulo \(x^n-1\).
Thus \(c(x)\in\langle F(x)^4\rangle\) if and only if all four blocks
belong to \(\mathcal D\). Since \(\gcd(f(x),F(x))=1\), the remaining condition
for membership in \(\mathcal C_\delta\) is \(f(x)\mid c(x)\), or equivalently,
\[
0=c(\alpha)=\sum_{i=0}^3 a_i,\qquad
a_i=\alpha^i u_i(\alpha)^4.
\]
For each \(i\), the map \(u_i\mapsto a_i\) is a bijection from
\(\mathcal D\) onto \(\mathbb F_Q\), since the fourth power map is a
field automorphism. The four blocks occupy disjoint coordinate sets, so a
quadruple with \(j\) nonzero entries gives a word of weight \(jQ/2\).

The first three entries determine the fourth, so \(Q^3\) quadruples
have sum zero. Exactly one is zero, and none has only one nonzero entry.
If exactly two entries are nonzero, they must be equal, giving
\(\binom{4}{2}(Q-1)\) choices. If exactly three are nonzero, choose the
zero position and assign distinct nonzero values to the first two
remaining positions. Their sum fills the last position, giving
\(4(Q-1)(Q-2)\) choices. The remaining
\[
Q^3-1-6(Q-1)-4(Q-1)(Q-2)=(Q-1)(Q^2-3Q+3)
\]
quadruples have four nonzero entries. This proves the formula.
\end{proof}

\begin{remark}\label{rem:lifted-wild-gap}
For this family, the gap between either multiplier bound and the number
of nonzero weights is unbounded. Since \(\dim\mathcal C_\delta=3\delta\) and
\(\operatorname{ord}_N(b)=\delta\), the identity term alone in
\eqref{eq:BG1-orbit-formula} gives
\[
B_{G_1}(\mathcal C_\delta)-s(\mathcal C_\delta)
\geq \frac{2^{3\delta}-1}{4n\delta}-3
=\frac{2^{2\delta}+2^\delta+1}{4\delta}-3
\longrightarrow\infty
\]
as \(h\) tends to infinity through odd integers, with \(\delta=2h\).

For the full multiplier stabilizer, take \(\zeta=\alpha\).
Since \(f(x)\) is the unique factor of multiplicity one in \(f(x)F(x)^4\),
a unit \(\nu\) modulo \(n\) preserves the multiplicities if and only if
\(\nu\Gamma_1=\Gamma_1\). As \(\Gamma_1=\langle 2\rangle\), we have
\(S_e=\langle 2\rangle\). Thus \cref{res:n005-T1} gives
\(\lvert A_{\mathcal C_\delta}\rvert=\varphi(4)\delta=2\delta\).
Since \(b\) has order \(\delta\), \eqref{eq:ambient-order} gives
\([\widetilde G_{\mathcal C_\delta}:\widetilde G_1]=2\).
Each \(\widetilde G_{\mathcal C_\delta}\)-orbit is therefore a union of
at most two \(\widetilde G_1\)-orbits. Restriction to \(\mathcal C_\delta\)
preserves these orbits, so
\[
B_{G_{\mathcal C_\delta}}(\mathcal C_\delta)
\geq \tfrac12 B_{G_1}(\mathcal C_\delta)
\geq \frac{2^{2\delta}+2^\delta+1}{8\delta}
\longrightarrow\infty.
\]
For example, when \(\delta=10\), \cref{res:lifted-wild-bound} gives
\(B_{G_1}(\mathcal C_\delta)=26325\). Hence
\(B_{G_{\mathcal C_\delta}}(\mathcal C_\delta)\geq
\lceil 26325/2\rceil=13163>4092=N\).
Even \(\min\{N,B_{G_{\mathcal C_\delta}}(\mathcal C_\delta)\}\)
tends to infinity, whereas \(s(\mathcal C_\delta)=3\).
\end{remark}

\subsection{Global and local computations for two small codes}

For the next two examples we compare direct row reduction with the
formulas in \cref{res:lifted-closed-fixed,thm:affine-return}.
The following observation applies to every stabilizing multiplier.

\begin{proposition}\label{res:n012-T4}
For \(d\in A_{\mathcal C}\), let \(M^{\mathrm{loc}}_{d,A,\lambda}\)
be the matrix of \(\chi L_{d,A,\lambda}\chi^{-1}\) in an
\(\mathbb F_q\)-basis of \(\prod_{j\in J}\mathcal A_j\), where
\(\chi\) is the CRT isomorphism in~\eqref{eq:decom}.
Then \(M^{\mathrm{loc}}_{d,A,\lambda}\) is similar to the global
matrix \(M_{d,A,\lambda}\) in~\eqref{eq:global-fixed-dim}.
\end{proposition}
\begin{proof}
By \cref{res:n012-transport} and~\eqref{eq:decom},
\(\Phi\circ\chi^{-1}\) conjugates \(\chi L_{d,A,\lambda}\chi^{-1}\)
to \(\mathsf T_{d,A,\lambda}|_{\mathcal C}\).
Thus the two matrices are similar and have the same nullity
after subtracting \(I_K\) from each.
\end{proof}

\begin{example}\label{res:n012-T5}
Let
\[
\mathbb F_4=\mathbb F_2(\alpha),\qquad \alpha^2+\alpha+1=0,
\]
and take \(P=2\), \(n=5\) and \(N=10\). Using the factorization
\[
x^5+1=(x+1)(x^2+\alpha x+1)
       (x^2+(\alpha+1)x+1),
\]
\hspace*{0pt}we choose the exponent vector \((2,0,2)\). This gives
\[
\begin{aligned}
g(x)&=(x+1)^2(x^2+(\alpha+1)x+1)^2=x^6+(\alpha+1)x^4+(\alpha+1)x^2+1,\\
h(x)&=(x^2+\alpha x+1)^2=x^4+(\alpha+1)x^2+1.
\end{aligned}
\]
Then \(K=4\), and \(\mathcal C=\langle g(x)\rangle\) is a
repeated-root cyclic code.  Its canonical lifted multiplier is
\[
b=9\pmod{10},\qquad \operatorname{ord}_{10}(b)=2.
\]
Use the polynomial basis
\[
g(x),\quad xg(x),\quad x^2g(x),\quad x^3g(x)
\]
of \(\mathcal C\). For each of the \(60\) elements
\(\mathsf T_{b^u,A,\lambda}\) of \(\widetilde G_1\), we computed the
nullity of \(M_{b^u,A,\lambda}-I_4\) in this basis. The frequencies
for the two ambient groups are
\[
\begin{array}{c|rrr}
\text{Fixed-space dimension}&0&2&4\\ \hline
\text{Elements of }\widetilde G_1&48&11&1\\
\text{Elements of }\widetilde G_0&28&1&1
\end{array}
\]
An independent computation using \cref{res:lifted-closed-fixed} gives
the same frequencies. Applying \cref{res:orbit-principle} yields
\[
\begin{aligned}
B_{G_1}(\mathcal C)
&=\frac{48(4^0-1)+11(4^2-1)+(4^4-1)}{60}=7,\\
B_{G_0}(\mathcal C)
&=\frac{28(4^0-1)+(4^2-1)+(4^4-1)}{30}=9.
\end{aligned}
\]
Enumerating all \(4^4=256\) codewords gives the weight enumerator
\[
W_{\mathcal C}(X)=1+30X^4+225X^8
\]
and confirms that there are \(7\) nonzero \(G_1\)-orbits and \(9\) nonzero
\(G_0\)-orbits.  Hence
\[
s(\mathcal C)=2<B_{G_1}(\mathcal C)=7<B_{G_0}(\mathcal C)=9.
\]
The roots of \(x^2+\alpha x+1\) are inverse primitive fifth roots of
unity. Hence, by \cref{res:n005-T1}, a unit modulo \(10\) stabilizes
\(\mathcal C\) if and only if it is congruent to \(\pm1\) modulo \(5\).
Thus \(A_{\mathcal C}=\{1,9\}=\langle b\rangle\), so the full multiplier
stabilizer gives the same bound as the canonical lift.
\end{example}

In the next example, both steps in enlarging the group strictly
reduce the number of nonzero orbits.

\begin{example}\label{ex:ternary-comparison}
Let \(q=3\), \(P=3\), \(n=8\), and \(N=24\). Take
\[
h(x)=(x-1)^2(x^2+x+2)^2,\qquad
g(x)=\frac{x^{24}-1}{h(x)}.
\]
The polynomial \(x^2+x+2\) is irreducible over \(\mathbb F_3\).
Its roots are \(\alpha\) and \(\alpha^3\), where \(\alpha^4=-1\).
Thus \(\alpha\) has order \(8\) and \(h(x)\mid(x^8-1)^3=x^{24}-1\).
The code \(\mathcal C=\langle g(x)\rangle\) is a ternary repeated-root
cyclic \([24,6]\) code with two active primary components.

By~\eqref{eq:b}, \(b\equiv1\pmod{3}\) and
\(b\equiv3\pmod{8}\), giving \(b=19\) modulo \(24\).
Since every multiplier fixes the root \(1\), \cref{res:n005-T1}
shows that \(a\in\mathbb Z_{24}^*\) stabilizes \(\mathcal C\) if and
only if raising to the \(a\)-th power preserves \(\{\alpha,\alpha^3\}\).
Equivalently, \(a\bmod 8\in\{1,3\}\). Hence
\[
\langle b\rangle=\{1,19\}\subsetneq A_{\mathcal C}=\{1,11,17,19\}.
\]

The additional multiplier \(\mu_{17}\) fixes both residue fields
because \(17\equiv1\pmod8\), but \(17\equiv-1\pmod3\), so it sends
\(z\) to \(z^{-1}\) in~\eqref{eq:v2}. For each component we have
\(e=1\), \(\ell=1\), and the cycles of \(\tau^\ell\) are \((0)\)
and \((1,2)\). For \(\mu_{17}\) the norm is \(\nu=1\), so
\(H_{\mathcal O}=\begin{pmatrix}1&2\end{pmatrix}\) has rank one.
The fixed-field degrees are \(1\) and \(2\), and hence
\[
D_{17,0,1}=1(2-1)+2(2-1)=3.
\]
For \(-\mu_{17}\) we have \(\nu=-1\). Only the two-cycle satisfies
\(\nu^{|Q|}=1\), and its column is \(1+(-1)=0\).
Thus \(D_{17,0,-1}=1(1-0)+2(1-0)=3\). This shows why a norm
different from one can give a nonzero contribution for a general
multiplier, unlike the canonical lift in \cref{res:lifted-closed-fixed}.

We evaluated~\eqref{eq:full-nullity} for all \(192\) triples
\((d,A,\lambda)\in A_{\mathcal C}\times\mathbb Z_{24}
\times\mathbb F_3^*\). Independently, we expressed
\(\lambda x^{A+di}g(x^d)\bmod(x^{24}-1)\) in the basis
\((x^jg(x))_{j=0}^5\) for \(0\leq i<6\) and computed the nullity
of \(M_{d,A,\lambda}-I_6\). The two methods agree for every triple
and give the following frequencies.
\[
\begin{array}{c|rrrrrrr}
\text{Fixed-space dimension}&0&1&2&3&4&5&6\\ \hline
\text{Elements of }\widetilde G_0&21&14&9&2&1&0&1\\
\text{Elements of }\widetilde G_1&33&30&25&2&5&0&1\\
\text{Elements of }\widetilde G_{\mathcal C}&33&90&25&38&5&0&1
\end{array}
\]
Averaging \(3^{D_{d,A,\lambda}}-1\) over each group as in
\cref{res:orbit-principle} gives
\[
B_{G_0}(\mathcal C)=\frac{960}{48}=20,\qquad
B_{G_1}(\mathcal C)=\frac{1440}{96}=15,\qquad
B_{G_{\mathcal C}}(\mathcal C)=\frac{2496}{192}=13.
\]
Enumerating the \(3^6\) codewords \(u(x)g(x)\) with \(\deg u<6\) yields
\[
W_{\mathcal C}(X)=1+48X^{10}+24X^{12}+112X^{15}+342X^{16}
+104X^{18}+96X^{19}+2X^{24}.
\]
Thus all three inequalities in~\eqref{eq:bounds} are strict.
\[
s(\mathcal C)=7<B_{G_{\mathcal C}}(\mathcal C)=13
<B_{G_1}(\mathcal C)=15<B_{G_0}(\mathcal C)=20.
\]
In particular, the minimum distance is \(d_{\min}=10\), so the
possible nonzero weights lie between \(10\) and \(24\). Among the
three orbit counts, only \(B_{G_{\mathcal C}}(\mathcal C)\) improves
on the resulting bound \(N-d_{\min}+1=15\).
\end{example}

\subsection{Strict improvement and equality for a duplicated binary code}

In the preceding ternary example, \(\mu_{17}\) fixes both
residue fields but sends \(z\) to \(z^{-1}\). In the binary family
below, the check polynomial is square-free, so each active primary
component has only one layer. We show that the codewords are precisely
the pairs \((w,w)\) with \(w\) a binary word of even weight.
This representation lets us compare the group actions on even subsets
of \(\mathbb Z_n\) and determine when the orbit bounds improve strictly
and when they are exact.

For an odd integer \(n\ge5\), set
\[
F_n(x)=1+x+\cdots+x^{n-1},\qquad
\mathcal{C}_n=\left\langle(x+1)^2F_n(x)\right\rangle
\subseteq\mathbb F_2[x]/(x^{2n}-1).
\]

\begin{proposition}\label{res:n002-T4}
The code \(\mathcal{C}_n\) is a repeated-root cyclic code and
satisfies
\[
\dim \mathcal{C}_n=n-1,
\qquad
\mathcal{C}_n=\{(w,w):w\in\mathbb F_2^n,\ \operatorname{wt}_H(w)\text{ even}\},
\]
with
\[
\operatorname{WS}(\mathcal C_n)
=\{4,8,\ldots,2n-2\},
\qquad
s(\mathcal{C}_n)=\frac{n-1}{2}.
\]
Moreover, \(B_{G_1}(\mathcal{C}_n)<B_{G_0}(\mathcal{C}_n)\).
\end{proposition}
\begin{proof}
Define
\[
g_n(x)=(x+1)^2F_n(x)=(x+1)(x^n+1).
\]
Since \(n\) is odd, \(x^n+1=(x+1)F_n(x)\) is square-free
by~\eqref{eq:squarefree}.  On the other hand,
\[
x^{2n}-1=(x^n+1)^2=(x+1)^2F_n(x)^2.
\]
Thus \(g_n(x)\) contains the repeated factor \((x+1)^2\), and hence
\(\mathcal C_n\) is a repeated-root cyclic code.  Its check polynomial is
\[
h(x)=\frac{x^{2n}-1}{g_n(x)}=F_n(x).
\]
Since \(F_n(x)\) is square-free, \(m_j=1\) for every
\(j\in J\). Moreover,
\(\dim_{\mathbb F_2}\mathcal C_n=\deg h(x)=n-1\).

By~\eqref{eq:A-Phi}, each codeword of \(\mathcal C_n\) has a unique
representation \(g_n(x)u(x)\) with \(\deg u(x)<n-1\). Put
\[
w(x)=(1+x)u(x).
\]
Then \(\deg w(x)<n\), and
\[
g_n(x)u(x)=(1+x)(1+x^n)u(x)=w(x)+x^nw(x).
\]
In vector form, the right-hand side is the duplicated vector \((w,w)\).
Moreover, the coefficient sum of \(w(x)\) is
\(w(1)=(1+1)u(1)=0\), so \(w\) has even Hamming weight.  The map
\[
u(x)\longmapsto(1+x)u(x)
\]
is injective on the space of polynomials over \(\mathbb F_2\) of
degree less than \(n-1\), and both its domain and the even-weight
subspace of \(\mathbb F_2^n\) have dimension \(n-1\).
Consequently it maps onto that subspace, proving
\[
\mathcal C_n
 =\{(w,w):w\in\mathbb F_2^n,\ \operatorname{wt}_H(w)\text{ even}\}.
\]
Because \(n\) is odd, the possible nonzero even weights of \(w\) are
\(2,4,\ldots,n-1\).  Hence the nonzero weights of \((w,w)\) are
\(4,8,\ldots,2n-2\), and their number is \((n-1)/2\).

Take \(b\) as in~\eqref{eq:b} with \(q=P=2\).
Consider two even-weight vectors \(w_1,w_2\in\mathbb F_2^n\) with
\[
\operatorname{supp}(w_1)=\{0,1\},
\qquad
\operatorname{supp}(w_2)=\{0,2\},
\]
and let \(c_i=(w_i,w_i)\in\mathcal C_n\).  Since the field is binary,
the scalar part of \(G_0\) is trivial, and a cyclic shift of \(c_i\)
translates \(\operatorname{supp}(w_i)\) modulo \(n\).  Translation preserves
the unordered difference of a two-element support.  The corresponding
differences are \(\{\pm1\}\) and \(\{\pm2\}\), which are distinct for odd
\(n\ge5\).  Thus \(c_1\) and \(c_2\) lie in distinct \(G_0\)-orbits.

Because \(b\equiv2\pmod n\), the multiplier \(\mu_b\) multiplies the
indices of \(w\) by \(2\) modulo \(n\).  Therefore, it maps
\(\{0,1\}\) to \(\{0,2\}\), so \(c_1\) and \(c_2\) lie in the same
\(G_1\)-orbit. This orbit contains at least two distinct \(G_0\)-orbits.
Since \(G_0\le G_1\), it follows that
\(B_{G_1}(\mathcal C_n)<B_{G_0}(\mathcal C_n)\).
\end{proof}

\begin{example}\label{res:n002-T5}
Taking \(n=5\) in the preceding family gives the binary repeated-root cyclic
code of length \(10\)
\[
\begin{aligned}
\mathcal{C}_5
 &=\left\langle (x+1)^2
 (x^4+x^3+x^2+x+1)\right\rangle=\langle1+x+x^5+x^6\rangle
 \subseteq\mathbb F_2[x]/\langle x^{10}-1\rangle.
\end{aligned}
\]
It has dimension \(4\). By \cref{res:n002-T4}, duplicating
each even-weight word of length \(5\) doubles its weight. The ten
words of weight \(2\) and the five words of weight \(4\) therefore
give the weight enumerator
\[
W_{\mathcal{C}_5}(X)=1+10X^4+5X^8,
\]
so \(s(\mathcal C_5)=2\).

Since \(\mathbb F_2^*=\{1\}\), the action of \(G_0\) reduces to
cyclic translation of supports in \(\mathbb Z_5\).  The two-element
subsets form two orbits, according as the difference between their elements
is \(\pm1\) or \(\pm2\), whereas all four-element subsets form a single
orbit.  Therefore, \(B_{G_0}(\mathcal C_5)=3\).

The canonical lifted multiplier is \(b=7\pmod{10}\), which has order \(4\).
On the underlying length-five vectors, the induced shift--multiplier action
is
\[
i\longmapsto2^ui+A\pmod5.
\]
Since \(\mathbb F_5^*=\langle2\rangle\), these maps form the
\(2\)-transitive affine group on \(\mathbb F_5\). The group is
transitive on pairs by \(2\)-transitivity and on four-element subsets
because their complements are singletons. Thus each nonzero weight
class is a single orbit and \(B_{G_1}(\mathcal C_5)=2\).

For an independent check, we count fixed vectors on \(\mathcal C_5\).
The \(40\) elements of \(\widetilde G_1\) have the following frequencies.
\[
\begin{array}{c|rrrr}
\text{Fixed-space dimension}&0&1&2&4\\ \hline
\text{Elements of }\widetilde G_1&8&20&10&2
\end{array}
\]
An affine map fixing every pair setwise fixes each singleton, since
each singleton is the intersection of two distinct pairs. Thus a group
element acts trivially on \(\mathcal C_5\) exactly when
\(2^u\equiv1\pmod5\) and \(A\equiv0\pmod5\). This gives \(u=0\)
and \(A\in\{0,5\}\). The kernel is therefore \(\langle\rho^5\rangle\),
and the induced group has order \(20\). Applying Burnside's lemma
to the ambient group gives
\[
B_{G_1}(\mathcal C_5)=
\frac{8(2^0-1)+20(2^1-1)+10(2^2-1)+2(2^4-1)}{40}=2.
\]
Consequently,
\[
s(\mathcal C_5)=B_{G_1}(\mathcal C_5)=2
<3=B_{G_0}(\mathcal C_5).
\]
\end{example}

\begin{theorem}\label{res:n005-T4}
For every odd integer \(n\geq5\), the code \(\mathcal C_n\) has
\(A_{\mathcal C_n}=\mathbb Z_{2n}^*\). Moreover,
\[
B_{G_{\mathcal C_n}}(\mathcal C_n)<B_{G_1}(\mathcal C_n)
\quad\Longleftrightarrow\quad
\operatorname{ord}_n(2)<\varphi(n).
\]
\end{theorem}
\begin{proof}
In \(g_n(x)\), the factor \(x+1\) has multiplicity \(2\), and every
other irreducible factor of \(x^n-1\) has multiplicity \(1\).
Every unit modulo \(2n\) fixes the zero cyclotomic coset and permutes
the nonzero cosets. Hence \(A_{\mathcal C_n}=\mathbb Z_{2n}^*\)
by \cref{res:n005-T1}.

By \cref{res:n002-T4}, we can identify each nonzero codeword
\((w,w)\) with the nonempty even subset \(\operatorname{supp}(w)\)
of \(\mathbb Z_n\). Put \(H=\langle2\rangle\leq\mathbb Z_n^*\).
Since \(b\equiv2\pmod n\) and reduction modulo \(n\) maps
\(\mathbb Z_{2n}^*\) onto \(\mathbb Z_n^*\), the actions of \(G_1\)
and \(G_{\mathcal C_n}\) on these subsets are given by
\[
i\longmapsto ui+c,\qquad c\in\mathbb Z_n,
\]
with \(u\) ranging over \(H\) and \(\mathbb Z_n^*\), respectively.
If \(\operatorname{ord}_n(2)=\varphi(n)\), then \(H=\mathbb Z_n^*\),
so the two groups have the same orbits.

Suppose now that \(H\) is a proper subgroup of \(\mathbb Z_n^*\).
We show that two distinct \(G_1\)-orbits merge under \(G_{\mathcal C_n}\).
Since \(2\) generates \(\mathbb Z_5^*\), we have \(n\geq7\).
Let \(T=\{0,1,3\}\subseteq\mathbb Z_n\). We first show that every
affine permutation \(f(i)=ui+c\) satisfying \(f(T)=T\) has \(u\in H\).
Write \((x,y,z)=(f(0),f(1),f(3))\), taking representatives in \(T\).
Then
\[
3y-2x-z\equiv0\pmod n,\qquad u\equiv y-x\pmod n.
\]
For \((x,y,z)=(0,1,3)\), we have \(u=1\). For the other five
permutations, the integer \(3y-2x-z\) takes the values
\(8,-5,7,-7,-3\). Since \(n\geq7\) is odd, the congruence can
hold only for \(n=7\) and \((x,y,z)=(1,3,0)\) or \((3,0,1)\).
The corresponding slopes are \(2\) and \(4\) modulo \(7\), both in \(H\).

Choose \(a\in\mathbb Z_n^*\setminus H\) and set
\(S=\mathbb Z_n\setminus T\). Both \(S\) and \(aS\) have even
cardinality \(n-3\) and lie in the same \(G_{\mathcal C_n}\)-orbit.
If \(hS+c=aS\) for some \(h\in H\) and \(c\in\mathbb Z_n\), then
taking complements gives \(hT+c=aT\). Thus the affine permutation
\(i\mapsto a^{-1}hi+a^{-1}c\) preserves \(T\), so \(a^{-1}h\in H\).
This contradicts \(a\notin H\). Hence \(S\) and \(aS\) lie in distinct
\(G_1\)-orbits, proving the strict inequality.
\end{proof}

In particular, \cref{res:n005-T4} gives a strict improvement for
\(n=7^k\), \(k\geq1\), since the powers of \(2\) reduce modulo \(7\)
to \(\{1,2,4\}\), a proper subgroup of \(\mathbb Z_7^*\).
The same conclusion holds when \(n\) is odd and has at least two
distinct prime divisors. Indeed, the CRT then gives at least four
solutions of \(u^2=1\) in \(\mathbb Z_n^*\), so this group cannot be
cyclic.

\begin{example}\label{ex:seven-comparison}
For \(n=7\), the two strict improvements can be seen in a single
calculation. By \cref{res:n002-T4}, \(s(\mathcal C_7)=3\).
On the underlying length-seven vectors, \(G_0\), \(G_1\), and
\(G_{\mathcal C_7}\) act by the affine maps \(i\mapsto ai+A\)
over \(\mathbb F_7\), with \(a\) ranging over \(\{1\}\),
\(\langle2\rangle\) and \(\mathbb F_7^*\), respectively.
We count the orbits of nonempty even subsets of \(\mathbb F_7\).

The identity fixes \(2^6-1=63\) such subsets, and a nonidentity
translation fixes none. For \(a\ne1\) of order \(h\), each of the
seven maps with slope \(a\) has one fixed point and \(6/h\) cycles of
length \(h\). Each choice of cycles determines whether the fixed point
must be included to obtain even cardinality. Excluding the empty set
leaves \(2^{6/h}-1\) choices. The cyclic group \(\mathbb F_7^*\) has one element of order \(2\),
two of order \(3\) and two of order \(6\). Burnside's lemma gives
\[
B_{G_0}(\mathcal C_7)=\frac{63}{7}=9,\qquad
B_{G_1}(\mathcal C_7)=\frac{63+14\cdot3}{21}=5,\qquad
B_{G_{\mathcal C_7}}(\mathcal C_7)
=\frac{63+14\cdot3+7\cdot7+14}{42}=4.
\]
Thus
\[
s(\mathcal C_7)=3<B_{G_{\mathcal C_7}}(\mathcal C_7)=4
<B_{G_1}(\mathcal C_7)=5<B_{G_0}(\mathcal C_7)=9.
\]
\end{example}

In \cref{res:n002-T5} the lifted bound is exact, whereas in
\cref{ex:seven-comparison} even the full multiplier stabilizer leaves
more than one orbit in a weight class. The next result determines
when equality holds and when the full multiplier bound exceeds the
trivial bound \(s(\mathcal C_n)\leq 2n\).

\begin{corollary}\label{cor:odd-sharpness}
Let \(n\geq5\) be odd. Each of \(B_{G_1}(\mathcal C_n)\) and
\(B_{G_{\mathcal C_n}}(\mathcal C_n)\) equals \(s(\mathcal C_n)\)
if and only if \(n=5\). Moreover,
\[
B_{G_{\mathcal C_n}}(\mathcal C_n)>2n
\quad\Longleftrightarrow\quad n\geq13.
\]
\end{corollary}
\begin{proof}
For \(n=5\), both bounds are exact by \cref{res:n002-T5} and
the nesting of the groups. For \(n\geq7\), consider the complements
in \(\mathbb Z_n\) of
\[
T_1=\{0,1,2\},\qquad T_2=\{0,1,3\}.
\]
Both complements have even size \(n-3\) and hence correspond to
codewords of weight \(2(n-3)\) by \cref{res:n002-T4}. The elements
of \(T_1\) form a three-term arithmetic progression. No ordering
\((x,y,z)\) of \(T_2\) satisfies \(2y=x+z\) modulo \(n\), since
\(2y-x-z\) takes only the values \(-4,-1,5\).
Affine permutations preserve arithmetic progressions and commute
with taking complements. Thus the two codewords lie in distinct
\(G_{\mathcal C_n}\)-orbits. By \cref{res:orbit-principle},
\(s(\mathcal C_n)<B_{G_{\mathcal C_n}}(\mathcal C_n)
\leq B_{G_1}(\mathcal C_n)\).

There are \(2^{n-1}-1\) nonempty even subsets of \(\mathbb Z_n\),
and each orbit under the full affine group has size at most
\(n\varphi(n)\). Hence
\[
B_{G_{\mathcal C_n}}(\mathcal C_n)
\geq\frac{2^{n-1}-1}{n\varphi(n)}
\geq\frac{2^{n-1}-1}{n(n-1)}.
\]
At \(n=13\), we have \(2^{12}-1=4095>4056=2\cdot13^2\cdot12\).
As \(n\) increases by one, \(2^{n-1}-1\) more than doubles, while
\(2n^2(n-1)\) grows by a factor of \((n+1)^2/(n(n-1))<2\)
for \(n\geq13\). Thus \(2^{n-1}-1>2n^2(n-1)\) for all \(n\geq13\).

For \(n=5,7\), the full multiplier bounds are \(2,4\), respectively,
by \cref{res:n002-T5,ex:seven-comparison}. To check \(n=9,11\),
let \(j(a,c)\) denote the number of cycles of \(i\mapsto ai+c\)
on \(\mathbb Z_n\). A fixed support is a union of cycles. Since
\(n\) is odd, at least one cycle has odd length. Adding or removing this cycle
pairs each even union with an odd one. By Burnside's lemma, the number of
orbits of nonempty even supports for slopes in \(H'\leq\mathbb Z_n^*\)
and all translations is
\begin{equation}\label{eq:odd-support-orbits}
\frac{1}{n|H'|}\sum_{a\in H'}\sum_{c\in\mathbb Z_n}
\bigl(2^{j(a,c)-1}-1\bigr).
\end{equation}
For \(H'=\mathbb Z_n^*\) and \(n=9\), the cycle counts \(1,3,5,9\)
occur \(18,20,15,1\) times, respectively. For \(n=11\), the counts
\(1,2,3,6,11\) occur \(10,44,44,11,1\) times, respectively. Thus
\[
B_{G_{\mathcal C_9}}(\mathcal C_9)
=\frac{20\cdot3+15\cdot15+255}{54}=10,\qquad
B_{G_{\mathcal C_{11}}}(\mathcal C_{11})
=\frac{44+44\cdot3+11\cdot31+1023}{110}=14.
\]
Both are below the corresponding code lengths.
\end{proof}

Table~\ref{tab:odd-orbits} lists the three orbit counts obtained
from~\eqref{eq:odd-support-orbits} with \(H'=\{1\}\),
\(\langle2\rangle\) and \(\mathbb Z_n^*\), respectively.
For \(n=15\), the full multiplier stabilizer reduces the bound from
\(303\) to \(183\), yet both counts exceed the code length \(30\).

\begin{table}[!ht]
\caption{Orbit Bounds and Numbers of Nonzero Weights for \(\mathcal C_n\)}
\label{tab:odd-orbits}
\centering
\renewcommand{\arraystretch}{1.15}
\setlength{\tabcolsep}{10pt}
\begin{tabular}{cccccc}
\hline
\(n\)&\(N=2n\)&\(s(\mathcal C_n)\)&\(B_{G_0}(\mathcal C_n)\)&
\(B_{G_1}(\mathcal C_n)\)&\(B_{G_{\mathcal C_n}}(\mathcal C_n)\)\\
\hline
 5 & 10 & 2 &    3 &   2 &   2\\
 7 & 14 & 3 &    9 &   5 &   4\\
 9 & 18 & 4 &   29 &  10 &  10\\
11 & 22 & 5 &   93 &  14 &  14\\
13 & 26 & 6 &  315 &  36 &  36\\
15 & 30 & 7 & 1095 & 303 & 183\\
17 & 34 & 8 & 3855 & 519 & 260\\
\hline
\end{tabular}
\end{table}

\section{Concluding Remarks}
\label{sec:conclusion}

For repeated-root cyclic codes, we enlarged \(G_0\) first by the canonical
CRT lift of the Frobenius exponent and then by all multipliers that
preserve the factor multiplicities of the generator polynomial. Since
these multipliers merge orbits only within a weight class,  the resulting
bounds on the number of distinct nonzero weights satisfy
\[
s(\mathcal C)\le B_{G_{\mathcal C}}(\mathcal C)
\le B_{G_1}(\mathcal C)\le B_{G_0}(\mathcal C).
\]

For the canonical lift, relative norms and truncated \(p\)-adic
valuations determine the fixed-subcode dimensions and the ranks of
the individual lifting obstructions. For the full multiplier
stabilizer, each primary cycle leads to a matrix over a fixed field
with at most \(P\) columns. The resulting dimension formula recovers the canonical case and, together with the layer
recursion, gives the sum of the obstruction ranks on each primary
cycle.

The two binary families illustrate how the sharpness of the multiplier
bounds depends on the code. For \(\mathcal C_\delta\), both
\(B_{G_1}(\mathcal C_\delta)\) and \(B_{G_{\mathcal C_\delta}}(\mathcal C_\delta)\)
tend to infinity with \(\delta\), although \(s(\mathcal C_\delta)=3\). For the family \(\mathcal C_n\)
with odd \(n\geq5\), the lifted bound is always strictly smaller than
\(B_{G_0}(\mathcal C_n)\). The full multiplier stabilizer further
reduces the orbit count if and only if
\(\operatorname{ord}_n(2)<\varphi(n)\). Each multiplier bound equals
\(s(\mathcal C_n)\) if and only if \(n=5\), and the full multiplier
bound exceeds the code length \(2n\) precisely when \(n\geq13\).

\section*{Acknowledgment}
This work was supported by the National Natural Science Foundation of China
under Grants 62201009 and 62402004, the Natural Science Foundation of Anhui
Province under Grant 2508085QA033, and in part by the Talent Research
Foundation of Anhui Agricultural University, China, under Grant rc482402.

\end{document}